\documentclass{article}
\usepackage{graphicx} 

\usepackage{tikz-cd}
\usepackage[T1]{fontenc}
\usepackage[utf8]{inputenc}

\usepackage{amsmath}
\usepackage{amsthm}
\usepackage{amssymb}

\usepackage[backend=bibtex,citestyle=numeric,bibstyle=numeric,maxcitenames=3,maxbibnames=10,giveninits=true]{biblatex}

\DeclareNameAlias{default}{family-given}

\usepackage[text={6in,9.5in},centering]{geometry}

\usepackage{enumerate}

\usepackage[hidelinks]{hyperref}

\usepackage{todonotes}

\usepackage{txfonts}

\theoremstyle{plain} 

\newtheorem{definition}{Definition}[section]

\newtheorem{corollary}[definition]{Corollary}

\newtheorem{example}[definition]{Example}
\newtheorem{lemma}[definition]{Lemma}

\newtheorem{proposition}[definition]{Proposition}
\newtheorem{question}[definition]{Question}
\newtheorem{remark}[definition]{Remark}
\newtheorem{theorem}[definition]{Theorem}

\newcommand{\eg}{e.g.}
\newcommand{\ie}{i.e.}

\DeclareMathOperator{\lowerSet}{\downarrow}

\newcommand{\cb}{\overline{B}} 

\newcommand{\cons}{\mathrm{Cons}}

\newcommand{\defiff}{\stackrel{\vartriangle}{\iff}} 

\newcommand{\join}{\ensuremath{\bigvee}} 

\newcommand{\meet}{\ensuremath{\bigwedge}} 

\def\twoheaddownarrow{\rlap{$\downarrow$}\raise-.5ex\hbox{$\downarrow$}}
\def\twoheaduparrow{\rlap{$\uparrow$}\raise.5ex\hbox{$\uparrow$}}

\newcommand{\upperSetOf}[1]{\ensuremath{\mathop{\uparrow} {#1}}} 

\newcommand{\defeq}{\coloneqq}

\newcommand{\Comp}{\mathrm{Comp}}

\newcommand{\Strong}{\mathrm{Strong}}
\newcommand{\Weak}{\mathrm{Weak}}

\newcommand{\D}{\mathbb{D}} 

\newcommand{\N}{\mathbb{N}}
\newcommand{\Q}{\mathbb{Q}}
\newcommand{\R}{\mathbb{R}}

\title{A Computational Scott Model for Complete Metric Spaces}
\author{Pietro Di Gianantonio\thanks{Department of Mathematics and
    Informatics, University of Udine, Udine, Italy,
    Email:
    \href{mailto:pietro.digianantonio@uniud.it}
    {\texttt{pietro.digianantonio@uniud.it}}}
    \and
    Abbas Edalat\thanks{Department of Computing, Imperial College
    London, London, United Kingdom, Email:
    \href{mailto:a.edalat@imperial.ac.uk}
    {\texttt{a.edalat@imperial.ac.uk}}} \and    
    Amin Farjudian\thanks{School of Mathematics, University of
    Birmingham, Birmingham, United Kingdom, Email:
    \href{mailto:A.Farjudian@bham.ac.uk}
    {\texttt{A.Farjudian@bham.ac.uk}}}
}

\date{}

\begin{document}

\maketitle

\begin{abstract}
We develop a computational model for complete metric spaces via bounded-complete domains (bc-domains). In general, the complete metric space is embedded as a dense subset of the maximal set of the bc-domain, and our main result proves that this embedding becomes a homeomorphism onto the maximal set if and only if the metric space satisfies the finite intersection property (FIP) of closed balls. As a consequence, we obtain bc-domain representability for a large class of complete metric spaces which includes compact metric spaces, Euclidean spaces, $L^1(\mu)$, and dual Banach spaces which include many spaces arising in functional analysis and PDEs. In contrast with the previous constructions in the literature, our construction admits a weakly effective structure for computable complete metric spaces, and a fully effective structure for separable Hilbert spaces, which makes it suitable for computation over the represented spaces. Since the category of bc-domains and Scott continuous maps is Cartesian closed, our construction can be lifted to function spaces, and in the special case of Hilbert spaces, an effective structure can be obtained on the function spaces as well. 
\end{abstract}



\section{Introduction}

Approximation lies at the heart of computation over continuous structures such as Banach spaces. Domain theory~\parencite{AbramskyJung94-DT,Gierz_et_al:ContinuousLattices:2003,Goubault-Larrecq:Non_Hausdorff_topology:2013} provides a strong notion of approximation via the way-below relation, allowing ideal mathematical objects to be approached through (finitely-representable) approximations. Within this framework, a domain serves as a space of approximations whose maximal elements represent the ideal objects of interest.

In this context, a core problem is to determine when a given topological space $(X, \tau)$ admits a faithful domain-theoretic representation, in the sense that there exists a domain $ (D, \sqsubseteq)$ for which $(X, \tau)$ is homeomorphic to the space $\mathrm{Max}(D)$ of maximal elements of $D$. Beyond mere existence, one seeks representations that have richer categorical properties and admit an effective structure. It is known that every complete metric space arises as the maximal space of its domain of formal balls~\parencite{Edalat_Heckmann:computational_model_metric_spaces:1998}, but this construction does not, in general, produce \emph{bounded-complete} domains (bc-domains). This limitation is significant when working with function spaces, because while the category of continuous domains and Scott continuous maps is not Cartesian closed, the subcategory of bc-domains is Cartesian closed~\parencite[Corollary~4.1.6]{AbramskyJung94-DT}.

It is indeed known that complete metric spaces admit bc-domain representations~\parencite{Ciesielski_Flagg_Kopperman:Polish:2002,Kopperman_Kunzi_Waszkiewicz:bc_Domain_models:2004}, but these representations are not given explicitly and come without an effective structure (see Sections~\ref{subsubsec:bc-domain-rep} and~\ref{sec:Effectively-Given-Domains}). As such, a gap remains between the existence of bc-domain models and their computationally viable realization. To address this problem, we start with the poset $B(X)$ of formal balls associated with a metric space $X$, which provides a canonical domain representation whenever $X$ is complete. Then, to obtain bounded completeness, we apply the \emph{free bc-domain construction} of~\textcite{Yuan_Kou:Consistent_Hoare_powerdomains:2014} to $B(X)$. This construction is canonical and is characterized by a universal property.

With this construction, we obtain a bc-domain within which $X$ can be embedded as a dense subset of the maximal elements. To obtain full representability, the canonical embedding must be surjective onto the set of maximal elements of the bc-domain. We characterize the complete metric spaces for which the free bc-domain construction yields a representation as those that satisfy the finite intersection property (FIP) of closed balls (Definition~\ref{def:FIP_closed_balls}). Our result shows that this property  characterizes when the free bc-domain construction recovers the original space without introducing extra ideal (maximal) elements. The FIP of closed balls is well known in functional analysis and is closely related to compactness phenomena and duality. For instance, it holds for all dual Banach spaces by virtue of the Banach–Alaoglu theorem, and also for certain non-dual spaces such as $L^1(\mu)$, while failing for  spaces such as $c_0$ and $C([0,1])$. 

Another contribution of our work concerns effectiveness. For applications in computable analysis, it is essential that the representing domain have an effective structure (Definition~\ref{def:eff_given}). While the domain of formal balls inherits a weakly effective structure from any computable metric space~\parencite{Edalat_Sundeharuf:Banach:1999}, to the best of our knowledge, no effective structure has been given for the bc-domain representations of~\parencite{Ciesielski_Flagg_Kopperman:Polish:2002,Kopperman_Kunzi_Waszkiewicz:bc_Domain_models:2004}. These are built from families of closed sets, with a crucial dependence on inclusion relations between finite intersections of closed sets. Such inclusion relations, even when restricted to closed balls, are not semi-decidable in general (Appendix~\ref{sec:appendix:non-semi-dec-theorem}).

In contrast, the construction presented here yields an effectively given bc-domain for separable Hilbert spaces (Theorem~\ref{thm:effective_Hilbert}) and weakly effectively given bc-domains for a significantly broader class of spaces, {\ie}, complete metric spaces equipped with computable metric structures (Theorem~\ref{thm:weakly_effective}). As such, by working with formal balls and passing to the free bc-domain, our construction avoids the non-decidable inclusion tests that arise in earlier approaches. As a result, the approximation relation can be made recursively enumerable on a natural basis, providing a computationally viable model of the space. Moreover, the bounded-complete models that we develop lend themselves well to function space construction. 

The class of spaces covered by our results includes all dual Banach spaces, such as Euclidean spaces and reflexive Sobolev spaces $W^{k,p}$ (with $p \in (1,\infty)$) that arise in the study of partial differential equations, and some non-dual spaces. The framework developed here thus provides a uniform method for embedding such spaces into computational models that support higher-order constructions. Our results show that order-theoretic constructions can capture subtle geometric properties of Banach spaces while providing effective structures suitable for computation.

\subsection{Structure of the Paper and Contributions}

The structure of the paper is as follows:

\begin{itemize}
    \item We begin in Section~\ref{sec:prelim} with the necessary background on domain theory, formal balls, free bounded-complete domains, and effectively given domains. We also introduce the finite consistency property (FCP) of formal balls and finite intersection property (FIP) of closed balls.

    \item In Section~\ref{sec:dense_embedding}, we apply the free bc-domain construction to the domain of formal balls of a complete metric space. We show that every complete metric space embeds homeomorphically into a dense subset of the maximal elements of the resulting bc-domain and investigate the associated densely injective property.

    \item The main representability results are established in Section~\ref{sec:bc_dom_rep}. We prove that, for complete metric spaces, the free bc-domain construction yields a representation if and only if the space satisfies the finite intersection property of closed balls. This provides a domain-theoretic characterization of a classical geometric property of Banach spaces.

    \item Section~\ref{sec:effective_structure} is devoted to effectiveness. We show that the construction yields weakly effectively given bc-domains for complete metric spaces equipped with computable metric structures. For separable Hilbert spaces, we obtain fully effectively given bc-domains.

    \item Section~\ref{sec:concluding_remarks} concludes the main body of the paper with a discussion of open questions and possible directions for future work.

\item Finally, in Appendix~\ref{sec:appendix:non-semi-dec-theorem}, we present some relevant non-semi-decidability results, which, in particular, provide further justification for introducing our framework.
\end{itemize}

\section{Preliminaries}
\label{sec:prelim}

To avoid unnecessary complications, all metric spaces considered in our domain representations are assumed to be non-empty. We use the notation $A \subset B$ to denote that $A$ is a proper subset of $B$, {\ie}, $A \subseteq B$ and $A \neq B$. We also write $A \subseteq_f B$ to denote that $A$ is a finite subset of $B$. Accordingly, for any given set $X$, we write $P(X)$, $P_f(X)$, and $P^+_f(X)$ to denote the powerset, the set of finite subsets, and the set of non-empty finite subsets, of $X$, respectively. 
\subsection{Domain Theory}

We recall some basic concepts from domain theory. For a detailed account, the reader may refer to~\parencite{AbramskyJung94-DT,Gierz_et_al:ContinuousLattices:2003,Goubault-Larrecq:Non_Hausdorff_topology:2013}. Assume that $\D \equiv ( D, \sqsubseteq)$ is a partially ordered set (poset). We say that $\D$ is pointed if it has a least element $\bot \in D$. For $A \subseteq D$, we write $\join A$ and $\meet A$ to denote the join and meet of $A$, respectively, when they exist. Furthermore, we define $\upperSetOf{A} := \{ x \in D \mid \exists a \in A: a \sqsubseteq x \}$, {\ie}, the upper set generated by $A$. A set $S \subseteq D$ is said to be consistent (or bounded) in $\D$, written as $\cons_{\D}(S)$, if it has an upper bound in $D$, {\ie}:
\begin{equation*}
\cons_{\D}(S) \defiff
    \exists d \in D, \forall s \in S: \ s \sqsubseteq d.
\end{equation*}
When $\D$ is clear from the context, we just write $\cons(S)$. Note that the empty set is consistent whenever $D \neq \emptyset$, which is the case in the current article.

A non-empty subset $A \subseteq D$ is said to be directed if every finite subset has an upper bound in $A$, i.e.:
\begin{equation*}
    A \neq \emptyset \text{ and } \forall x, y \in A, \exists z \in A: \ (x \sqsubseteq z) \wedge (y \sqsubseteq z).
\end{equation*}
We write $A \subseteq_{\mathrm{dir}} D$ to indicate that $A$ is a directed subset of $D$.

For a poset $\D$, we say that an element $x \in D$ is way-below $y \in D$ (written $x \ll y$) if for every directed set $A \subseteq_{\mathrm{dir}} D$ for which $\join A$ exists:
\begin{equation*}
y \sqsubseteq \join A \implies \exists a \in A: x \sqsubseteq a.
\end{equation*}
For any subset $A \subseteq D$, we define $\twoheaddownarrow A := \{ y \in D \mid \exists a \in A: y \ll a\}$. When $A = \{ x\}$ is a singleton we may simply write $\twoheaddownarrow x$ instead of $\twoheaddownarrow \{ x \}$. The way-below relation is also known as the \emph{approximation} relation, and in domain-theoretic terms, the approximants of $x$ are the elements of $\twoheaddownarrow x$. A subset $B \subseteq D$ is said to be a \emph{basis} for $\D$ if every element $x \in D$ is the join of its approximants in the set $B$, i.e., if we let $B_x := B \cap \twoheaddownarrow x$, then for every $x \in D$, the set $B_x$ is directed and $x = \join B_x$. A poset which has a basis is said to be \emph{continuous}, and it is said to be $\omega$-continuous if it has a countable basis. 

A subset $O \subseteq D$ of a poset is said to be Scott open if:
\begin{enumerate}[(1)]
    \item $O$ is an upper set, i.e., $O = \upperSetOf{O}$.
    \item $O$ is inaccessible by directed joins, i.e., $\forall A \subseteq_{\mathrm{dir}} D$, if $\join A$ exists, then $\join A \in O \implies A \cap O \neq \emptyset$.
\end{enumerate}
The collection of these subsets forms a topology on $D$ called the Scott topology. It turns out that the structure preserving maps on posets are exactly those that are continuous with respect to the Scott topology. In other words, for any posets $(D_1, \sqsubseteq_1)$ and  $(D_2, \sqsubseteq_2)$ and any function $f: D_1 \to D_2$, $f$ is Scott-continuous if and only if it is monotonic and preserves the suprema of directed sets, {\ie}, for every directed set $A \subseteq D_1$ for which $\join A$ exists, we have $f(\join A) = \join f(A)$~\parencite[Proposition~4.3.5]{Goubault-Larrecq:Non_Hausdorff_topology:2013}.

At times, it is useful to \emph{lift} a (non-pointed) continuous poset by adding a bottom element. Let $\D \equiv ( D, \sqsubseteq)$ be a continuous poset and define $\D_\bot \defeq ( D_\bot, \sqsubseteq')$, in which $D_\bot \defeq D\cup\{\bot\}$ and $\sqsubseteq'$ is the extension of $\sqsubseteq$ by adding $\bot$ as the bottom element, {\ie}:
\begin{equation*}
    \forall a,b \in D_\bot: \quad a \sqsubseteq' b \iff (a = \bot) \vee (a \sqsubseteq b).
\end{equation*}
For simplicity, by an abuse of notation, we write $\sqsubseteq$ instead of $\sqsubseteq'$.

\begin{lemma}[Lifting]
\label{lemma:lifting}
Let $\D \equiv ( D, \sqsubseteq)$ be a continuous poset. Then:
\begin{enumerate}[(i)]
 \item $\D_\bot$ is a continuous poset, and $x\ll y$ in $\D_\bot$ iff $x=\bot$ or $x\ll y$ in $\D$;
\item If $B$ is a basis of $\D$, then $B\cup\{\bot\}$ is a basis of $\D_\bot$. Hence, $\D_\bot$ is $\omega$-continuous iff $\D$ is $\omega$-continuous.
\item The Scott open subsets of $D_\bot$ are $D_\bot$ itself together with the Scott open subsets of $D$. Thus, when $D\neq\emptyset$, $\mathrm{Max}(\D_\bot)=\mathrm{Max}(\D)$, with the same subspace topology.
\end{enumerate}
\end{lemma}

\begin{proof}
    Straightforward.
\end{proof}

A directed-complete partially ordered set (dcpo) is a poset $\D  = ( D, \sqsubseteq)$ that is closed under join of directed subsets. \emph{In this article, by a domain we mean a continuous dcpo}.

\begin{example}[Interval Domain: $\mathbb{IR}_\bot$]
\label{example:interval_domain}
    Consider the poset
    \begin{equation*}
        \mathbb{IR} \defeq \Big( \{ [ a, b] \mid a,b \in \R, a \leq b\}, \supseteq \Big),
    \end{equation*}
    {\ie}, the poset of closed real intervals ordered with superset relation. Then, $\mathbb{IR}$ is an $\omega$-continuous domain, with the rational intervals $B_1 \defeq \{ [ p, q] \mid p, q \in \Q, p \leq q\}$ as a countable basis. Via Lemma~\ref{lemma:lifting}, we obtain the lifting:
    \begin{equation*}
        \mathbb{IR}_\bot \defeq \Big( \{ [ a, b] \mid a,b \in \R, a \leq b\} \cup \{ \R \}, \supseteq \Big).
    \end{equation*}
    The way below relation on the interval domain has a simple characterization:
    \begin{equation*}
        \forall I, J \in \mathbb{IR}_\bot: \quad I \ll J \iff J \subseteq I^\circ,
    \end{equation*}
    {\ie}, $J$ is a subset of the interior of $I$.
\end{example}

One of the core properties of  continuous domains is the so-called \emph{interpolation property}:

\begin{lemma}[{\parencite[Lemma~2.2.15]{AbramskyJung94-DT}}]
\label{lemma:interpolation}
    Let $( D, \sqsubseteq)$ be a continuous domain, $B \subseteq D$ a basis for $( D, \sqsubseteq)$, $y \in D$ an element of $D$, and let $M \subseteq D$ be a finite set satisfying $M \ll y$, {\ie}, $\forall x \in M: x \ll y$. Then there exists $y' \in B$ such that $M \ll y' \ll y$.
\end{lemma}

\begin{proposition}
\label{prop:basis_sub_sup}
    Assume that $( D, \sqsubseteq)$ is a continuous domain and $B_0 \subseteq D$ is a basis for $( D, \sqsubseteq)$. 
    \begin{enumerate}[(i)]
        \item Any set $B$ satisfying $B_0 \subseteq B \subseteq D$ is a basis for $( D, \sqsubseteq)$.
        \item If $C \subseteq D$ is a subset which satisfies:
        \begin{equation*}
            \forall x \in C:  \neg \exists y \in D: x \ll y,
        \end{equation*}
        {\ie}, no element of $C$ approximates any element of $D$, then $B_0 \setminus C$ is also a basis for $( D, \sqsubseteq)$.        
    \end{enumerate}
\end{proposition}

\begin{proof}
    Straightforward.
\end{proof}

Domains can be constructed from the so-called \emph{abstract bases}:

\begin{definition}[Abstract basis]
  \label{def:abstract_basis}
  A pair $(B, \prec)$ consisting of a set $B$ and a binary relation
  $\prec\ \subseteq B \times B$ is said to be an abstract basis if the
  relation $\prec$ is transitive and satisfies the following
  interpolation property:
  \begin{itemize}
  \item For every finite subset $A \subseteq_f B$ and element
    $x \in B: A \prec x \implies \exists y \in B: A \prec y \prec x$.
  \end{itemize}
  Here, by $A \prec x$ we mean $\forall a \in A: a \prec x$. 
\end{definition}

For instance, the set of rational intervals with the relation
\begin{equation*}
    [p_1, q_1] \prec [p_2, q_2] \defiff [p_2, q_2] \subseteq (p_1, q_1)
\end{equation*}
is an abstract basis. Continuous domains may be constructed over abstract bases by \emph{rounded ideal completion}:

\begin{definition}[Rounded ideal]
  \label{def:rounded_ideal}
  A subset $I$ of an abstract basis $(B, \prec)$ is said to be a
  rounded ideal if it satisfies the following conditions:

  \begin{enumerate}[(i)]  
  \item $I$ is a lower set, {\ie}, $\forall y \in I, x \in B: x \prec
    y \implies x \in I$.

  \item \label{item:def_rounded_ideal_directed} $I$ is directed, {\ie}, for every finite set $A \subseteq I$,
    there exists an element $z \in I$ such that $A \prec z$.
  \end{enumerate}
\end{definition}
By taking $A = \emptyset$, condition~(\ref{item:def_rounded_ideal_directed}) implies that $I\neq \emptyset$. If we denote the set of the rounded
ideals of $(B, \prec)$ by $\mathrm{RId}(B, \prec)$, then $\big(\mathrm{RId}(B, \prec), \subseteq \big)$ is a continuous domain. For more on construction of domains using abstract bases, see~\parencite[Section~2.2.6]{AbramskyJung94-DT}
and~\parencite[Section~III-4]{Gierz_et_al:ContinuousLattices:2003}.

\subsubsection{Domain Representation and Formal Balls}

For any domain $\D \equiv ( D, \sqsubseteq)$, we let $\mathrm{Max}(\D)$ denote the set of maximal elements of $D$. By default, we assume that $\mathrm{Max}(\D)$ is equipped with the Scott subspace topology inherited from $\D$, denoted by $\sigma(\D)\big|_{\mathrm{Max}(\D)}$. A topological space $( X, \tau)$ is said to be \emph{domain representable} if there exists a domain $\D$ for which $\mathrm{Max}(\D)$ is homeomorphic to $( X, \tau)$. If, furthermore, $\D$ is equipped with an effective structure (Definition~\ref{def:eff_given}), then a framework is in place for computation on $( X, \tau)$ via $\D$.

In~\parencite[Proposition~3.3]{Edalat95:DT-fractals}, it was shown that every locally compact Hausdorff space $( X, \tau)$ has a representation by the domain $\D$ of the non-empty compact subsets of $X$ ordered by superset relation, which is also called the upper space of $( X, \tau)$. Here, we are more interested in non-locally-compact spaces, especially, the infinite-dimensional Banach spaces. By using formal balls~\parencite{Edalat_Heckmann:computational_model_metric_spaces:1998}, it can be demonstrated that every complete metric space is domain representable, and if, as a metric space, it has an effective structure, then the corresponding domain of formal balls can also be equipped with a weakly effective structure. Assume that $\R_{\geq 0} \defeq \{ x \in \R \mid x \geq 0\}$:

\begin{definition}[$B(X)$: (Pointed) poset of  formal balls]
    For any metric space $( X, d)$, let $
    \tilde{B}(X)$ denote the poset $(X \times \R_{\geq 0}, \sqsubseteq)$ ordered by:
    \begin{equation}
        \label{eq:formal_balls_order}
        \forall (x, r), ( y, s) \in X \times \R_{\geq 0}: \quad (x,r) \sqsubseteq (y,s) \defiff d( x, y) \leq r - s.
    \end{equation}  
    We define the (pointed) poset $B(X)$ of formal balls of $X$ to be the lifting $\tilde{B}(X)_\bot$ of the poset $\tilde{B}(X)$.
\end{definition}

\begin{remark}
In~\parencite{Edalat_Heckmann:computational_model_metric_spaces:1998}, the poset of formal balls is not required to be pointed. In the current article, the presence of a bottom element is necessary. For this reason, we have augmented the poset of formal balls with the bottom element. From Lemma~\ref{lemma:lifting}, we know that the lifting retains all the desirable order-theoretic properties.
\end{remark}

For any metric space $X$, the poset $B(X)$ is continuous~\parencite[Corollary~10]{Edalat_Heckmann:computational_model_metric_spaces:1998}. The way-below relation on $B(X)$ has a simple characterization~\parencite[Proposition~7]{Edalat_Heckmann:computational_model_metric_spaces:1998}:
\begin{equation}
\label{eq:formal_ball_way_below}
\Big( \forall \beta \in B(X): \bot \ll \beta \Big)  \text{ and } \Big( \forall (x, r), ( y, s) \in B(X):\  (x,r) \ll (y,s) \iff d( x, y) < r - s \Big).
\end{equation}

If we define
  \begin{equation}
  \label{eq:i_B}
    \left\{
    \begin{array}{rl}
      i_B: & X \to B(X),\\
      & x \mapsto  (x,0),
    \end{array}
    \right.
  \end{equation}
  then, by~\parencite[Theorem~13]{Edalat_Heckmann:computational_model_metric_spaces:1998}, the map $i_B$ is a homeomorphism between $X$ and
  $\mathrm{Max}(B(X))$. The poset $B(X)$ is a dcpo if and only if $X$ is a complete metric space~\parencite[Theorem~6]{Edalat_Heckmann:computational_model_metric_spaces:1998}, in which case, it is indeed a continuous domain~\parencite[Theorem~6 and Corollary~10]{Edalat_Heckmann:computational_model_metric_spaces:1998}. The domain $B(X)$ is $\omega$-continuous if and only if $X$ is a separable complete metric space~\parencite[Corollary~10]{Edalat_Heckmann:computational_model_metric_spaces:1998}. As a result:
  \begin{proposition}
  A metric space $( X, d)$ is separable and complete if and only if $B(X)$ is an $\omega$-continuous domain.      
  \end{proposition}

  \begin{remark}
      While the focus of the current article is on formal balls of metric spaces, the construction turns out to be fundamental in the study of quasi-metric spaces as well. In fact, the formal ball construction has been shown to be monadic on certain natural categories of quasi-metric spaces~\parencite{GoubaultLarrecq:Formal_ball_monads:2019}.
  \end{remark}

  \begin{remark}  
  Our notion of domain representation of a space $X$ by a domain $\D$ requires $\mathrm{Max}(\D)$ to be homeomorphic to $X$. This is in contrast with the notion of domain representability as used by Blanck~\parencite{Blanck:Domain_representability:1997}, where $X$ is merely required to be the continuous image of a sub-structure of $\D$~\parencite[Definition~1.3]{Blanck:Domain_representability:1997}. In fact, within Blanck's framework, every metric space---{\ie}, not necessarily complete---is domain representable~\parencite[Theorem 2.2]{Blanck:Domain_representability:1997}.      
  \end{remark}

\subsubsection{Bounded-Complete Domain (BC-Domain) Representation}
\label{subsubsec:bc-domain-rep}

A continuous domain $( D, \sqsubseteq)$ is said to be bounded-complete if every bounded subset $A \subseteq D$ has a join $\join A$. In particular, a non-empty bounded-complete domain $D\neq \emptyset$ must have a bottom element $\bot \in D$, because $\emptyset$ is bounded in a non-empty domain and $\join \emptyset = \bot$. Bounded-completeness is a desirable property of denotational models of higher-order computations ({\ie}, function spaces). To be more precise,  the category of bounded-complete  domains and Scott continuous maps is Cartesian closed~\parencite[Corollary~4.1.6]{AbramskyJung94-DT}.

Although the domain of formal balls is intuitive and can be made effective on commonly used separable complete metric spaces~\parencite{Edalat_Sundeharuf:Banach:1999}, in general, it is not bounded-complete. There are, however, general results in the literature on bc-domain representability of various subclasses of metric spaces. Following the results of~\parencite{Kamimura_Tang:Total_objects:1984,Edalat95:DT-fractals}, \citeauthor{Ciesielski_Flagg_Kopperman:Polish:2002} showed that every Polish space has an $\omega$-continuous bc-domain representation~\parencite[Theorem~10]{Ciesielski_Flagg_Kopperman:Polish:2002}. Coupled with~\parencite[Corollary~3.6]{Lawson:maximal_points:1997}, this shows that a metric space is Polish if and only if it has an $\omega$-continuous bc-domain representation. Subsequently, \citeauthor{Kopperman_Kunzi_Waszkiewicz:bc_Domain_models:2004} showed that every complete metric space is bc-domain representable~\parencite[Corollary~5.2]{Kopperman_Kunzi_Waszkiewicz:bc_Domain_models:2004}.

The bc-domain constructions of~\parencite{Ciesielski_Flagg_Kopperman:Polish:2002,Kopperman_Kunzi_Waszkiewicz:bc_Domain_models:2004}, however, have two drawbacks:
\begin{enumerate}[(1)]
    \item They are not given explicitly: both start from a family of closed sets in which every subfamily with the finite intersection property has a non-empty intersection, and, in general, such a family is only shown to exist~\parencite[Theorem~9 and Section~3]{Ciesielski_Flagg_Kopperman:Polish:2002}, \parencite[Corollary~5.2]{Kopperman_Kunzi_Waszkiewicz:bc_Domain_models:2004}. 

    \item No effective structure is given for them. Even when an explicit family is available, such as the closed balls of a space with the FIP of closed balls, the order between finite approximants is given by inclusions between finite intersections of closed sets, which is considerably more complex than the comparison $d(x,y) < r - s$ between two formal balls. Indeed, in a general computable Banach (or even Hilbert) space, already for three closed balls such inclusions are not even semi-decidable (Theorems~\ref{thm:non-semi-decidable} and \ref{thm:hilbert_non_semi_decidable}). So, it is not clear how the order of approximation could be made recursively enumerable.
\end{enumerate}

\subsubsection{Effectively Given Domains}
\label{sec:Effectively-Given-Domains}

While $\omega$-continuous bc-domains provide the semantic foundation for a computational framework, an effective structure is still required.

\begin{definition}
\label{def:eff_given}
Let $\D \defeq ( D, \sqsubseteq)$ be an $\omega$-continuous domain with a countable basis $B \subseteq D$ which has an effective enumeration $B = \{ b_0, b_1, b_2 , \ldots\}$. When $\D$ is pointed, we assume that $b_0 = \bot$. 

\begin{enumerate}[(i)]
    \item \label{item:weakly_eff_given} We say that the domain $\D$ is \emph{weakly} effectively given (with respect to the enumeration $\{ b_0, b_1, b_2 , \ldots\}$ of $B$) if the set $\{ ( i, j) \in \N \times \N \mid b_i \ll b_j\}$ is recursively enumerable.

\item \label{item:eff_given} Suppose $\D$ is bounded-complete. For a finite set of basis indices $S \subseteq_f \N$, define the strong and weak compatibility relations by:
\begin{equation*}
\begin{cases}
    \Strong(S) \defiff \exists k\in \N, \forall i \in S\colon b_i \ll b_k, \\
\Weak(S) \defiff \{ b_i \mid i \in S \} \text{ is bounded in } \D.    
\end{cases}
\end{equation*}
(Note: By bounded-completeness, $\Weak(S)$ implies existence of the join $\join_{i \in S} b_i$.)

We say that $\D$ is \emph{effectively given} (with respect to the enumeration $\{ b_0, b_1, b_2 , \ldots\}$ of $B$) if there is a decidable compatibility predicate $\Comp$ on finite sets of basis indices satisfying
\begin{equation}
\label{eq:Str_Comp_Weak}
\forall S \subseteq_f \N: \quad 
\Strong(S) \implies \Comp(S) \implies \Weak(S),    
\end{equation}
together with an effective join approximation condition, {\ie}, the relation
\begin{equation}
\label{eq:Join_Approx_J}
    J(k, S) \defiff b_k \ll \join_{i \in S} b_i
\end{equation}
is recursively enumerable (uniformly in $k$ and $S$). In other words, from a finite compatible set of basic approximants one can effectively enumerate the basic approximants of its join. In equation~\eqref{eq:Join_Approx_J}, if the join $\join_{i \in S}b_i$ does not exist, then the Turing machine enumerating $J$ does not output the pair $( k, S)$, for any $k \in \N$.
\end{enumerate}
In either case, an element $x \in D$ is said to be computable if $\{ i \in \N \mid b_i \ll x\}$ is recursively enumerable.
\end{definition}

\begin{proposition}
    Every effectively given domain is weakly effectively given as well.
\end{proposition}

\begin{proof}
    The proof follows by considering the special case where $S$ is a singleton in equation~\eqref{eq:Join_Approx_J}.
\end{proof}

\begin{remark}
Item~(\ref{item:eff_given}) of Definition~\ref{def:eff_given} provides a sufficient concrete-basis condition for effectiveness in Smyth's framework  of effectively given domains~\parencite{Smyth:Effectively:1977}, while the definition of weakly effectively given domains (Item~(\ref{item:weakly_eff_given}) of Definition~\ref{def:eff_given}) is taken from~\parencite{Edalat-Sunderhauf-dt-computability-on-reals99}. For working with function spaces, the stronger requirements of the original framework are needed, while a weakly effective structure is sufficient for analyzing computability of elements within the domain.
\end{remark}

\begin{remark}
In the definition of an effectively given domain (Item~(\ref{item:eff_given}) of Definition~\ref{def:eff_given}), the predicate $\Comp$ is a decidable notion of finite consistency lying between $\Strong$ and $\Weak$ compatibility. As observed by \textcite[Section~3]{Smyth:Effectively:1977}, one might wish $\Strong$ and $\Weak$ themselves to be decidable, but this is not preserved well enough under function-space constructions; it suffices to use some decidable predicate $\Comp$ lying between the two.
\end{remark}

Let us also recall the concept of a computable metric space. The following is adapted from~\parencite[Definition~8.1.2]{Weihrauch2000:book}:

\begin{definition}
\label{def:computable_metric_space}
A triple $( X, d, (\alpha_i)_{i \in \N})$ is said to be a computable metric space if:
    \begin{enumerate}[(i)]
        \item $( X, d)$ is a metric space;
        \item $(\alpha_i)_{i \in \N}$ is a dense sequence in $X$;
        \item The metric is computable on the dense sequence, {\ie}, the function $( m, n) \mapsto d( \alpha_m, \alpha_n)$ is computable uniformly in $m$ and $n$. In other words, there is an algorithm that, given $m$, $n$, and a precision parameter $k \in \N$, outputs a rational $q \in \Q$ satisfying $| q - d( \alpha_m, \alpha_n) | < 2^{-k}$.
    \end{enumerate}    
\end{definition}

A basic question that arises for any domain representation method, {\ie}, any method that constructs a domain $\D_X$ for any given metric space $X$ satisfying $X \cong \mathrm{Max}(\D_X)$, is whether a computable structure on $X$ is sufficient to obtain a (weakly) effective structure on $\D_X$. In~\parencite{Ciesielski_Flagg_Kopperman:Polish:2002,Kopperman_Kunzi_Waszkiewicz:bc_Domain_models:2004}, there is no discussion of an effective structure on the bc-domains. An analysis, however, shows that in both cases the order on the natural basis is given by a common predicate, {\ie}, whether the intersection of a finite family of closed sets is a subset of another closed set. For closed balls, this predicate is, in general, not even semi-decidable.

To be more precise, both methods start with a collection of closed sets $\Gamma$ as the basic ingredient, and then the bc-domains are constructed as posets of filters of closed sets. When $X$ satisfies the FIP of closed balls (Definition~\ref{def:FIP_closed_balls}), $\Gamma$ can be taken to be the set of closed balls $\cb( x, r)$, with $x \in X$ and $r \geq 0$. If, moreover, $X$ is separable, with a countable dense subset $X_0 \subseteq X$, then one may consider the countable set

\begin{equation*}
    \Gamma \defeq \{ \cb( x, r) \mid x \in X_0, r \in \Q_{> 0}\}.
\end{equation*}
The problem is that, determining $\bigcap_{1 \leq i \leq n} \cb( x_i, r_i)  \subseteq \cb( x_0, r_0)$ for a finite collection $\cb( x_0, r_0)$, $\cb( x_1, r_1)$, \ldots, $\cb( x_n, r_n)$ of closed balls is, in general, not semi-decidable. Even if the problem is restricted to three balls ($n=3$) it is still not semi-decidable. Consider the predicate:
\begin{equation*}
  P(x_1, x_2, x_3, r, R) \defiff
  \cb(x_1, r) \cap \cb(x_2, r) \cap \cb(x_3, r)
  \;\subseteq\;
  \cb(0, R), 
\end{equation*}
where $x_1$, $x_2$, and $x_3$ belong to a suitable countable dense subset of $X$ and $r, R \in \Q_{>0}$. Theorem~\ref{thm:non-semi-decidable} in Appendix~\ref{sec:appendix:non-semi-dec-theorem} shows that there exists a computable Banach space in which the predicate $P$ is not semi-decidable. That space, however, does not satisfy the FIP of closed balls (Remark~\ref{remark:appendix_scope}). Theorem~\ref{thm:hilbert_non_semi_decidable} further shows that $P$ need not be semi-decidable even in a computable Hilbert space (which, by Lemma~\ref{lemma:dual_implies_FIP}, must satisfy the FIP of closed balls), and even when the three balls have a non-empty intersection. So, we do not know whether the bc-domains of~\parencite{Ciesielski_Flagg_Kopperman:Polish:2002,Kopperman_Kunzi_Waszkiewicz:bc_Domain_models:2004} can be given an effective structure. Furthermore, comparing finite intersections of closed sets is intrinsically harder than comparing formal balls.

The domain of formal balls, on the other hand, can be weakly effectively given provided that there exists a computable structure on the underlying metric space $( X, d)$ (Definition~\ref{def:computable_metric_space}). This includes cases such as the $\ell^p$ spaces, with $p \in [1, \infty)$ computable, and certain $L^p(\mu)$ spaces with a suitable computable presentation. To address the lack of bounded-completeness, we apply the free bc-domain construction~\parencite{Yuan_Kou:Consistent_Hoare_powerdomains:2014} on the domain of formal balls.

\subsubsection{Free BC-Domains}

Assume that $\D \equiv ( D, \sqsubseteq)$ is a pointed domain. We say that a non-empty Scott closed subset $A \subseteq D$ is relatively consistent if every non-empty ﬁnite subset of $\twoheaddownarrow A$ is consistent~\parencite[Definition~2.4 and Lemma~2.5]{Yuan_Kou:Consistent_Hoare_powerdomains:2014}. Let $( RCL(\D), \subseteq)$ denote the relatively consistent lower powerdomain of $\D$, the elements of which are the relatively consistent Scott closed subsets of $D$. To avoid clutter in notation, we write $RCL(\D)$ to denote both the domain and its carrier set.
  
  From~\parencite[Theorem~2.6]{Yuan_Kou:Consistent_Hoare_powerdomains:2014},
  we know that $RCL(\D)$ is a bounded-complete domain (bc-domain) in
  which, for all $A,B \in RCL(\D)$, we have $A \ll B$ iff there is a
  non-empty finite consistent set $F \subseteq_f D$ such that
  $A \subseteq \lowerSet F \subseteq \twoheaddownarrow B$. In
  particular, for a ﬁnite and consistent subset $F \subseteq_f D$, we have
  $\lowerSet F \ll A$ iff $F \subseteq \twoheaddownarrow A$. As a result, a
  basic Scott open subset of $RCL(\D)$ is given by:
  \begin{equation}
    \label{eq:W_F}
   W_F := \{ A \in RCL(\D) \mid F \subseteq \twoheaddownarrow A\}, 
 \end{equation}
 where $F \subseteq_f D$ is a finite and consistent subset of $D$. 

  If we define the map:
  \begin{equation}
  \label{eq:i_R}
    \left\{
    \begin{array}{rl}
      i_R: & D \to RCL(\D),\\
      & d \mapsto \lowerSet d,
    \end{array}
    \right.
  \end{equation}
  then,
  by~\parencite[Theorem~3.3]{Yuan_Kou:Consistent_Hoare_powerdomains:2014},
  we know that $i_R$ is an embedding of $\D$ into $RCL(\D)$. By~\parencite[Theorem~3.3]{Yuan_Kou:Consistent_Hoare_powerdomains:2014}, the poset $( RCL(\D), \subseteq)$ is the free bc-domain over $\D$.

At times, it is more convenient to work with an alternative characterization of free bc-domains via ideal completion, as stated
in~\parencite[Theorem~3.5]{Yuan_Kou:Consistent_Hoare_powerdomains:2014}. Assume that $B \subseteq D$ is a basis for $\D$, and let $F_CB$ denote the
family of all non-empty ﬁnite consistent subsets of $B$. Consider
the binary relation $\ll_{H_C}$ on $F_CB$ defined by:
\begin{equation*}
  \forall F_1, F_2 \in F_CB: \quad F_1 \ll_{H_C} F_2 \defiff F_1
  \subseteq \twoheaddownarrow F_2.
\end{equation*}
Then, the domain $\mathrm{RId}( F_CB, \ll_{H_C})$ obtained by rounded
ideal completion~\parencite[Section~2.2.6]{AbramskyJung94-DT} of $F_CB$ with the binary relation $\ll_{H_C}$ is equivalent to $RCL( \D)$. As a consequence, it is also the free bc-domain over $\D$~\parencite[Theorems~3.4 and 3.5]{Yuan_Kou:Consistent_Hoare_powerdomains:2014} and we have the following embedding of $\D$ into $\mathrm{RId}( F_CB, \ll_{H_C})$:

  \begin{equation}
  \label{eq:i_H}
    \left\{
    \begin{array}{rl}
      i_H: & D \to \mathrm{RId}( F_CB, \ll_{H_C}),\\
      & d \mapsto \{ F \in F_CB \mid F \subseteq \twoheaddownarrow d
        \}.
    \end{array}
  \right.
  \end{equation}

  We also note that the free bc-domain is independent of the choice of the basis $B \subseteq D$:

  \begin{proposition}
  \label{prop:RId_Base_Independent}
      Assume that $B_1, B_2 \subseteq D$ are two bases for the domain $\D \equiv (D, \sqsubseteq)$. Then $\mathrm{RId}( F_C B_1, \ll_{H_C})$ and $\mathrm{RId}( F_C B_2, \ll_{H_C})$ are equivalent.
  \end{proposition}

  \begin{proof}
By~\parencite[Theorem~3.5]{Yuan_Kou:Consistent_Hoare_powerdomains:2014}, they are both equivalent to $RCL( \D)$.
  \end{proof}
  
For a basis $B$ of $\D$, we let $\eta : F_CB \to \mathrm{RId}( F_CB, \ll_{H_C})$ denote the map
\begin{equation}
    \label{eq:eta}
    \eta(F) \defeq \{ H \in F_CB \mid H \ll_{H_C} F \}. 
\end{equation}
By~\parencite[Proposition~2.2.22]{AbramskyJung94-DT}, $\eta(F_CB)$ is a basis of $\mathrm{RId}( F_CB, \ll_{H_C})$. For a general abstract basis, the relation of the abstract basis need not reflect the way-below relation between the principal rounded ideals~\parencite[Exercise~2.3.9(28)]{AbramskyJung94-DT}. For the free bc-domain, however, it does:

\begin{proposition}
\label{prop:eta_way_below_abs_basis}
  Let $\D \equiv ( D, \sqsubseteq)$ be a continuous domain with a basis $B \subseteq D$. Then:
  \begin{enumerate}[(i)]
    \item \label{item:eta_way_below_Phi_iso} The map $\Phi : \mathrm{RId}( F_CB, \ll_{H_C}) \to RCL(\D)$ defined by $\Phi(I) \defeq \join \{ \lowerSet F \mid F \in I \}$ is an isomorphism and $\Phi^{-1}(A) = \{ F \in F_C B \mid F \subseteq \twoheaddownarrow A \}$. Furthermore
    \begin{equation*}
    \begin{cases}
        \forall F \in F_CB:\ \Phi(\eta(F)) = \lowerSet F,\\
        \Phi \circ i_H = i_R.
    \end{cases}
    \end{equation*}
    \item \label{item:eta_way_below_abs_bas} $\forall F, G \in F_CB: \ \eta(F) \ll \eta(G) \iff F \ll_{H_C} G$.
  \end{enumerate}
\end{proposition}

\begin{proof}
\begin{enumerate}[(i)]
    \item The fact that $\Phi$ is an isomorphism and $\Phi^{-1}(A) = \{ F \in F_C B \mid F \subseteq \twoheaddownarrow A \}$ follows from~\parencite[Theorem~3.5]{Yuan_Kou:Consistent_Hoare_powerdomains:2014}.

Consider the set $B' \defeq \{ \lowerSet F \mid F \in F_CB \} \subseteq RCL(\D)$ and, for each $A \in RCL(\D)$, define $B'_A \defeq \{ Z \in B' \mid Z \ll A\}$. Since $A$ is relatively consistent, the set $B'_A$ is directed. Furthermore, any upper bound of $B'_A$ contains $B \cap \twoheaddownarrow A$ and as $A$ is Scott closed, any such upper bound must contain $A$ as well. Hence, $\join B'_A = A$.
    
As such, $B'$ is a basis of $RCL(\D)$, and, by~\parencite[Proposition~2.2.25]{AbramskyJung94-DT}, the map $\xi: \mathrm{RId}(B', \ll) \to RCL(\D)$ defined by $\xi(I) \defeq  \join I$ is an isomorphism. 

Then, consider the map $\gamma: \mathrm{RId}( F_CB, \ll_{H_C}) \to \mathrm{RId}(B', \ll)$ defined by $\gamma(I) \defeq \{ \lowerSet F \mid F \in I \}$. It is straightforward to verify that $\gamma$ is an isomorphism, $\Phi = \xi \circ \gamma$, and we have
\begin{equation}
\label{eq:Phi_eta_F}
 \Phi(\eta(F)) = \join \{ \lowerSet H \mid H \subseteq \twoheaddownarrow F \} = \lowerSet F,   
\end{equation}
and
\begin{equation*}
 \Phi( i_H(d)) = \join \{ \lowerSet H \mid H \subseteq \twoheaddownarrow d \} = \lowerSet d = i_R(d).   
\end{equation*}

\item By~\parencite[Theorem~2.6]{Yuan_Kou:Consistent_Hoare_powerdomains:2014}, for $F \in F_CB$ and $A \in RCL(\D)$, we have $\lowerSet F \ll A$ iff $F \subseteq \twoheaddownarrow A$. In particular, $\lowerSet F \ll \lowerSet G$ iff $F \ll_{H_C} G$. Furthermore, from (\ref{item:eta_way_below_Phi_iso}), we know that $\Phi$ is an order isomorphism. Hence:
        \begin{align*}
            & F \ll_{H_C} G \\
            \iff & \lowerSet F \ll \lowerSet G \  (\text{in } RCL(\D)) \\
(\text{since $\Phi^{-1}$ is an isomorphism})            \iff & \Phi^{-1}(\lowerSet F) \ll \Phi^{-1} (\lowerSet G) \ (\text{in } \mathrm{RId}( F_CB, \ll_{H_C})) \\
(\text{by~\eqref{eq:Phi_eta_F}})            \iff & \eta(F) \ll \eta (G).
        \end{align*}
\end{enumerate}
This completes the proof.
\end{proof}

\subsection{FCP of Formal Balls and FIP of Closed Balls}

We say that a poset $P$ has the finite consistency property (FCP)  if:
    \begin{equation}
    \label{eq:def_FCP}
        \forall A \subseteq P: \quad  \Big(\forall F \subseteq_f A: \cons_P(F) \Big) \iff \cons_P(A).
    \end{equation}

In this article, we are mainly interested in the case where $P$ is the (continuous) poset $B(X)$ of formal balls of some metric space $X$.

\begin{definition}[FCP of Formal Balls]
\label{def:FCP_formal_balls}
    We say that a metric space $X$ has the finite consistency property (FCP)  of formal balls if the poset $B(X)$ of formal balls of $X$ has the FCP.
\end{definition}

If $P$ is a poset and $A \subseteq P$, then consistency of $A$ implies consistency of any of its (finite) subsets. As such, the ($\impliedby$) direction of~\eqref{eq:def_FCP} holds for any poset $P$ and any of its subsets. The ($\implies$) direction, however, does not hold in general, even for the poset $B(X)$ of formal balls of a complete metric space $X$~\parencite[Section~2.1]{Edalat_Heckmann:computational_model_metric_spaces:1998}.\footnote{Also, see Example~\ref{example:FIP_not_topological_metric}.} The property does not hold in general, even for the smaller class of Banach spaces, as will be shown in Examples~\ref{example:c0_not_FIP} and~\ref{example:C_0_1_not_FIP} below. As such, not every complete metric space has the FCP of formal balls. The converse, however, always holds:

\begin{proposition}
    Every metric space $(X,d)$ which has the FCP of formal balls is complete.
\end{proposition}

\begin{proof}
    If $X = \emptyset$ then it is clearly complete. Otherwise, assume that $(x_n)_{n \in \N}$ is a Cauchy sequence in $X$. Without loss of generality (by passing to a subsequence if necessary) we assume that:
    \begin{equation*}
        \forall n \in \N, \forall m \geq n: \quad d( x_n, x_m) \leq 2^{-n}.
    \end{equation*}
    Consider the family $A \defeq \{ (x_n , 2^{-n}) \mid n \in \N \}$ of formal balls in $B(X)$. Every finite subset $F\subseteq_f A$ is consistent, because:
    \begin{itemize}
        \item If $F=\emptyset$, then $\bot$ is an upper bound of $F$.
        \item If $F \neq \emptyset$, then assume that $F = \{ (x_{i_1}, 2^{-i_1}), \ldots, (x_{i_k}, 2^{-i_k})\}$ in which $i_1 < i_2 < \cdots < i_k$. Then, $(x_{i_k}, 0)$ is an upper bound of $F$.
    \end{itemize}
    As $X$ is assumed to have the FCP of formal balls, the family $A$ must have an upper bound $(y,r) \in B(X)$ for some $y \in X$ and $r \geq 0$, which combined with the fact that $(y,r) \sqsubseteq (y,0)$, implies that $(y,0)$ is an upper bound of $A$. Hence, we conclude that:
    \begin{equation*}
        \forall n \in \N: (x_n, 2^{-n}) \sqsubseteq (y,0) \implies \forall n \in \N: d(x_n, y) \leq 2^{-n} \implies \lim_{n \to \infty} d(x_n, y) = 0.
    \end{equation*}
    We conclude that $\lim_{n \to \infty} x_n = y \in X$.    
\end{proof}

For a metric space $( X, d)$, we write $B(x,r) \defeq \{ y \in X \mid d( x,y) < r\}$ and $\cb(x, r) \defeq \{ y \in X \mid d( x,y) \leq r\}$ to denote the open and closed balls with center $x \in X$ and radius $r \geq 0$, respectively. For each formal ball $\beta \defeq (x,r)$, we denote its corresponding closed ball by $\hat{\beta} \defeq \cb( x, r)$ and for convenience, we let $\hat{\bot} \defeq X$. Furthermore, let $( \hat{B}( X), \supseteq)$ denote the poset of closed balls of $X$ with superset relation, lifted by adding $X$ as the bottom element in case $X$ is not a closed ball. 

\begin{proposition}
\label{prop:cons_A_y0_0}
    Assume that $X \neq \emptyset$ and $A \defeq \{ \beta_k \in B(X) \mid k \in K \}$ is a family of formal balls. Then:
    \begin{equation*}
        \cons_{B(X)}(A) \iff \exists y_0 \in X, \forall k \in K: \beta_k \sqsubseteq (y_0, 0).
    \end{equation*}
\end{proposition}

\begin{proof}
    The ($\impliedby$) direction is immediate. For the ($\implies$) direction, we have:
    \begin{equation*}
        \cons_{B(X)}(A) \iff \exists y_0 \in X, r_0 \geq 0, \forall k \in K: \beta_k \sqsubseteq (y_0, r_0).
    \end{equation*}
    The result follows from the fact that $(y_0, r_0 ) \sqsubseteq (y_0, 0)$.
\end{proof}

In general, the poset $(B(X), \sqsubseteq)$ of formal balls and $( \hat{B}( X), \supseteq)$ of closed balls are not isomorphic. Nonetheless, the consistency relations on the two posets are compatible, in the following sense:

\begin{proposition}
\label{prop:formal_balls_cons_closed_intersection}
    Assume that $X \neq \emptyset$, $A \defeq \{ \beta_k \in B(X) \mid k \in K \}$ is a family of formal balls, and let $\hat{A} \defeq \{ \hat{\beta}_k \in \hat{B}(X) \mid k \in K\}$ be its corresponding family of closed balls. Then:
    \begin{equation*}
        \cons_{B(X)}(A) \iff \bigcap \hat{A} \neq \emptyset.
    \end{equation*}
\end{proposition}

\begin{proof}
    Since $\bot$ is the least element of $B(X)$ and $\hat{\bot} = X$ is the identity of intersection in $X$, we focus on the case where $\bot \notin A$. So, we assume that $A = \{ (x_k, r_k ) \in B(X)\mid k \in K\}$. We have:
    \begin{align*}
        & \cons_{B(X)}(A) \\
        (\text{By Proposition~\ref{prop:cons_A_y0_0}})  \iff & \exists y_0 \in X, \forall k \in K: (x_k, r_k) \sqsubseteq (y_0, 0)\\
        (\text{By~\eqref{eq:formal_balls_order}}) \iff & \exists y_0 \in X, \forall k \in K: d(x_k, y_0) \leq r_k.\\
        (\text{By definition of $\cb(x_k,r_k)$}) \iff & \exists y_0 \in X, \forall k \in K: y_0 \in \cb(x_k,r_k)\\
        \iff & \exists y_0 \in X: y_0 \in \bigcap \hat{A}.
    \end{align*}
    This completes the proof
\end{proof}

Hence, we can relate the FCP of formal balls to the well-known finite intersection property (FIP) of closed balls.

\begin{definition}[FIP of Closed Balls]
\label{def:FIP_closed_balls}
    We say that a metric space $(X, d)$ satisfies the (countable) finite intersection property (FIP) of closed balls if, for any (countable) family ${\cal A} \defeq \{ \cb( x_i, r_i) \mid i \in I\}$ of closed balls:
    \begin{equation*}
         (\forall {\cal A}_0 \subseteq_f {\cal A}: \bigcap {\cal A}_0 \neq \emptyset) \iff \bigcap {\cal A} \neq \emptyset 
    \end{equation*}    
\end{definition}

The following lemma shows that, on all metric spaces, the FCP of formal balls is indeed equivalent to the FIP of closed balls. 

\begin{lemma}[FCP-FIP]
\label{lemma:FCP_FIP}
A non-empty metric space $(X,d)$ has the FCP of formal balls if and only if it has the FIP of closed balls.    
\end{lemma}

\begin{proof}
    Follows from Proposition~\ref{prop:formal_balls_cons_closed_intersection}.
\end{proof}

We rely on the FCP-FIP Lemma for our main results. The FCP of formal balls is necessary for working with constructions involving formal balls, while the FIP of closed balls is more intuitive and has been studied in the functional analysis literature.

\begin{proposition}
\label{prop:separable_FIP_countable_FIP}
Assume that $X$ is a separable metric space. Then, $X$ satisfies the FIP of closed balls if and only if it satisfies the countable FIP of closed balls.
\end{proposition}

\begin{proof}
    The ($\implies$) direction holds for all metric spaces. To prove the ($\impliedby$) direction, recall that every separable metric space is Lindel\"of. Assume that ${\cal A} \defeq \{ \cb( x_i, r_i) \mid i \in I\}$ is a family of closed balls in $X$ with empty intersection. Since $X$ is Lindel\"of, a countable sub-family ${\cal B} \subseteq {\cal A}$ must have empty intersection. If $X$ satisfies the countable FIP of closed balls, then a finite sub-family ${\cal A}_0 \subseteq_f {\cal B}$ must have empty intersection.
\end{proof}

By a simple application of the Banach-Alaoglu theorem (see, {\eg},
  \parencite[Theorem~8.4.1]{Narici_Beckenstein:TVS:Book:2011}), we can show that every dual Banach space satisfies the FIP of closed balls:

\begin{lemma}
\label{lemma:dual_implies_FIP}
    Assume that $(X, \| \cdot \|)$ is a dual Banach space, i.e., it is the continuous dual of a Banach space $Y$. Then, $(X, \| \cdot \|)$ satisfies the FIP of closed balls.
\end{lemma}

\begin{proof}
     By the Banach-Alaoglu theorem, every closed
  ball in $X$ is weak-* compact. Since the weak-* topology is Hausdorff (hence, well-filtered) it satisfies the FIP of compact subsets~\parencite[Fact~8.3.7]{Goubault-Larrecq:Non_Hausdorff_topology:2013}.\footnote{In fact, every family of weak-* compact subsets of $X$ with the finite intersection property must have non-empty intersection.}
\end{proof}

\textcite[Page~60]{lindenstrauss:Extension_compact_operators:1964} showed that $L^1(\mu)$ satisfies the FIP of closed balls, even though in general it is not a dual space ({\eg}, $L^1([0,1])$). So, having the FIP of closed balls is strictly more general than being a dual space. 

There are, however, non-dual Banach spaces that do not satisfy the FIP of closed balls:

\begin{example}
\label{example:c0_not_FIP}
    Consider the space $c_0 \defeq \{ s: \N \to \R \mid \lim_{n \to \infty} s( n)= 0\}$ of null sequences with the supremum norm. The space $c_0$ is not a dual space~\parencite[Theorem~6.3.7]{Albiac_Kalton:Banach_Theory:Book:2006} and does not satisfy the FIP of closed balls. For instance, define:
    \begin{equation*}
        \forall n \in \N: \ b_n \defeq \cb( e_n, 1/2),
    \end{equation*}
    where $e_n( n) = 1$ and $\forall i \neq n: e_n (i) = 0$. The family ${\cal B} \defeq \{ b_n \mid n \in \N\}$ has non-empty finite intersections, but for every $x \in \ell^\infty$ satisfying $x \in \bigcap{\cal B}$, we must have $\forall n \in \N: x_n = 1/2$. As such, $x \in \ell^\infty\setminus c_0$, which implies that $\bigcap{\cal B}=\emptyset$ in $c_0$. Intuitively, the intersection snaps out of $c_0$ into its bidual $\ell^\infty$.
\end{example} 

\begin{example}
\label{example:C_0_1_not_FIP}
    Consider the Banach space $C([0,1])$ of continuous real functions on $[0,1]$, with the supremum norm. By~\parencite[Proposition~4.3.11]{Albiac_Kalton:Banach_Theory:Book:2006}, it contains a subspace isometric to $c_0$. Hence, by~\parencite[Theorem~6.3.7]{Albiac_Kalton:Banach_Theory:Book:2006}, it is not a dual space.

    The space $C([0,1])$ does not have the FIP of closed balls either. To see this, for each $n \geq 1$, we define:
    \begin{equation*}
        c_n \defeq 2^{-n}, \quad a_n \defeq 2^{-n} - 2^{-(n+2)}, \quad b_n \defeq 2^{-n} + 2^{-(n+2)}.
    \end{equation*}
    Notice that $c_n$ is the mid-point of the interval $[a_n, b_n]$, and these intervals are pairwise disjoint, {\ie}
    \begin{equation*}
        \forall i \neq j \geq 1: [a_i , b_i ] \cap [a_j, b_j] = \emptyset.
    \end{equation*}
    For each $n \geq 1$, let $\phi_n$ denote the tent function which satisfies $\phi_n( c_n) = 1$ and $\phi_n( a_n) = \phi_n( b_n) = 0$, defined by
    \begin{equation}
        \forall n \geq 1, \forall x \in [0,1]: \quad \phi_n( x) \defeq 
        \begin{cases}
            0, & \text{ if } x \leq a_n, \\
            2^{n+2}( x - a_n) & \text{ if } a_n \leq x \leq c_n, \\
            2^{n+2}( b_n - x), & \text{ if } c_n \leq x \leq b_n, \\
            0, & \text{ if } b_n \leq x.
        \end{cases}
    \end{equation}
    Next, for each $n \geq 1$, define the signed tent function $\hat{\phi}_n \defeq (-1)^n \phi_n$. Consider the family
    \begin{equation*}
        B \defeq \{ \cb( \hat{\phi}_n, 1/2) \mid n \geq 1 \}.
    \end{equation*}
    Every finite subfamily of $B$ has a non-empty intersection. Assume that $F \subseteq_f \N$ is a finite set of natural numbers and $B_F = \{ \cb( \hat{\phi}_n, 1/2) \mid n \in F \}$ is a finite subset of $B$. Then, we have
    \begin{equation*}
        \psi_F \defeq \frac{1}{2} \sum_{n \in F} \hat{\phi}_n \in \bigcap B_F.
    \end{equation*}
    No continuous function, however, can belong to $\bigcap B$. To obtain a contradiction, assume that $\psi \in \bigcap B$ for some continuous $\psi \in C([0,1])$. Then, we must have:
    \begin{equation*}
        \forall k \in \N: \quad \psi\Big( 2^{-(2k+1)} \Big) \leq - \frac{1}{2} , \quad \psi\Big(2^{-(2k+2)} \Big) \geq \frac{1}{2}.
    \end{equation*}
    As such, $\psi$ cannot be continuous at $0$, which contradicts $\psi \in C([0,1])$.
\end{example}

The FIP of closed balls is not a topological property of complete metric spaces:

\begin{example}
\label{example:FIP_not_topological_metric}
The set $\N$ with the metric $d_1(m,n) \defeq |m-n|$ satisfies the FIP of closed balls, since its closed balls are finite. Let $d_2$ be another metric on $\N$ defined by $d_2(n,n) \defeq 0$ and $d_2(m,n) \defeq 1 + 2^{-\min\{m,n\}}$ for $m \neq n$. Then, $d_2$ is an ultrametric, and it is complete, since distinct points are at distance at least $1$. Both $d_1$ and $d_2$ induce the discrete topology on $\N$. The closed balls $\cb_{d_2}(n, 1 + 2^{-n}) = \{ m \in \N \mid m \geq n \}$, $n \in \N$, have non-empty finite intersections but empty total intersection. Therefore, $(\N, d_2)$ does not satisfy the FIP of closed balls.
\end{example}

A slightly more striking example shows that, even for Banach spaces, the FIP of closed balls is not preserved under equivalent renorming. In particular, it is a metric property rather than a topological---or Banach-space isomorphic---property:

\begin{example}
\label{example:FIP_not_topological_Banach}
    Consider the Banach space $X \defeq \ell^\infty$, and for any $x = (x_n)_{n \in \N}\in \ell^\infty$, let
    \begin{equation*}
        \|x\|_\infty \defeq \sup_{n \in \N} |x_n|, \quad \|x\|_* \defeq \max \Big\{ \|x\|_\infty, 2 \limsup_{n \to \infty} |x_n| \Big\}.
    \end{equation*}
    We have, $\forall x \in \ell^\infty: \|x\|_\infty \leq \|x\|_* \leq 2 \|x\|_\infty$. As such, the two norms are equivalent. Since $(\ell^\infty, \| \cdot \|_\infty)$ is the continuous dual of $(\ell^1, \| \cdot \|_1)$, by Lemma~\ref{lemma:dual_implies_FIP}, the Banach space $(\ell^\infty, \| \cdot \|_\infty)$ satisfies the FIP of closed balls.

    The Banach space $(\ell^\infty, \| \cdot \|_*)$, however, does not satisfy the FIP of closed balls. Let $(e_n)_{n \in \N}$ be the standard unit vectors of $\ell^\infty$ satisfying
    \begin{equation*}
        \forall m,n \in \N: \quad e_n(m) = 
        \begin{cases}
            1, & \text{ if } n = m,\\
            0, & \text{ if } n \neq m.
        \end{cases}
    \end{equation*}
    For each $n \in \N$, we define $\cb_n \defeq \cb_*( 2e_n, 1)$. Assume that $F \subseteq_f \N$ is finite and non-empty and let $x^F = (x^F_n)_{n \in \N} \defeq \sum_{n \in F}e_n$. For each $n \in F$, the sequence $x^F - 2e_n$ satisfies
    \begin{equation*}
        \forall m \in \N; \quad (x^F-2e_n)_m =
        \begin{cases}
            -1, & \text{ if } m=n,\\
            1,  & \text{ if } m \in F \setminus \{ n \},\\
            0,  & \text{ if } m \notin F.\\
        \end{cases}
    \end{equation*}
    Thus, we have
    \begin{equation*}
        \begin{cases}
            \| x^F - 2e_n \|_\infty = 1,\\
            \limsup_{k \to \infty} | x^F_k - 2(e_n)_k | = 0.
        \end{cases}
    \end{equation*}
    Hence, we have $\forall n \in F: \| x^F - 2e_n \|_* = 1$, which implies that $x^F \in \bigcap_{n \in F}\cb_n$. We have now shown that every finite subfamily of $\{ \cb_n \mid n \in \N \}$ has non-empty intersection. 

    The total intersection $\bigcap_{n \in \N} \cb_n$, however, is empty. To obtain a contradiction, we assume that $x \in \bigcap_{n \in \N} \cb_n$. For each $n \in \N$, we must have
    \begin{equation*}
        | x_n - 2 | \leq \| x - 2e_n \|_\infty \leq \| x - 2e_n \|_* \leq 1,
    \end{equation*}
    where the last inequality follows from the assumption $x \in \bigcap_{n \in \N} \cb_n$. So, $\forall n \in \N: x_n \geq 1$, which implies that 
    \begin{equation}
    \label{eq:limsup_x_k_geq_1}
        \limsup_{k \to \infty} | x_k | \geq 1.
    \end{equation}
    On the other hand, from $x \in \cb_0$, we deduce $2 \limsup_{k \to \infty} | x_k - 2(e_0)_k| \leq 1$. Since $e_0$ has finite support, we must have $\limsup_{k \to \infty} | x_k | \leq 1/2$, which contradicts~\eqref{eq:limsup_x_k_geq_1}. Hence, $\bigcap_{n \in \N} \cb_n = \emptyset$.
\end{example}

\section{Dense Embedding}
\label{sec:dense_embedding}
    
If $X$ is a complete metric space with a dense subset $X_0$, then, by \parencite[Theorem~8]{Edalat_Heckmann:computational_model_metric_spaces:1998} and Lemma~\ref{lemma:lifting},
  the set:
  \begin{equation}
  \label{eq:B_0}
   B_0 \defeq (X_0 \times \Q_{> 0}) \cup \{ \bot \}   
  \end{equation}
  is a basis for the
  domain of formal balls $B(X)$. By applying the free bc-domain construction on the domain of formal balls of $X$, we
obtain a bc-domain $\mathrm{RId}( F_CB_0, \ll_{H_C})$. Recall the embeddings $i_B$ and $i_H$ from~\eqref{eq:i_B} and~\eqref{eq:i_H}, respectively. It is natural to pose the following question:

\begin{question}
\label{question:main_bcd_ideal}
Assume that $X$ is a complete metric space with a  dense subset $X_0$ and let $B_0$ be defined as in~\eqref{eq:B_0}. Does the
construction $\mathrm{RId}( F_CB_0, \ll_{H_C})$ provide a bc-domain
representation of $X$ via the canonical embedding $i_{HB}$? Equivalently, is the embedding:
  \begin{equation}
    \label{eq:i_HB}
    \left\{
      \begin{array}{rl}
        i_{HB} := i_H \circ i_B: & X \to \mathrm{RId}( F_CB_0, \ll_{H_C})\\
                                 & x \mapsto \{ F \in F_CB_0 \mid F \subseteq \twoheaddownarrow  (x, 0)\}
    \end{array}
    \right.
  \end{equation}
  a homeomorphism between $X$ and $\mathrm{Max}( \mathrm{RId}( F_CB_0, \ll_{H_C}))$?
\end{question}

We will see that the answer to Question~\ref{question:main_bcd_ideal} is negative in general. We will, however, obtain a positive result for a large class of complete metric spaces (Theorem~\ref{thm:FIP_iff_homeo}). In particular, we obtain a positive result for the class of dual Banach spaces (Corollary~\ref{cor:dual_implies_homeo}), which form an important class of Banach spaces used in, {\eg}, the numerical/analytical solution of PDEs. Furthermore, we show that, for any complete metric space $X$, the map
$i_{HB}$ embeds $X$ as a dense subset of the maximal set
$\mathrm{Max} (\mathrm{RId}( F_C B_0, \ll_{H_C}))$ of $\mathrm{RId}( F_C B_0, \ll_{H_C})$. In Section~\ref{subsec:Densely_Injective_Property}, we use the
fact that bc-domains (with their Scott topologies) coincide with
densely injective $T_0$
spaces~\parencite[Proposition~II-3.11]{Gierz_et_al:ContinuousLattices:2003}
to investigate lifting of maps on complete metric spaces $X$ to bc-domains
$\mathrm{RId}( F_C B_0, \ll_{H_C})$.

By~\parencite[Theorem~3.5]{Yuan_Kou:Consistent_Hoare_powerdomains:2014}, Question~\ref{question:main_bcd_ideal} can be posed equivalently in terms of the relatively consistent lower powerdomain construction. Assume that $( X, d)$ is a complete metric space.
By applying the free bc-domain construction on the domain of formal balls of $X$, we
obtain the bc-domain $RCL( B(X))$. Recall the embeddings $i_B$ and $i_R$ from~\eqref{eq:i_B} and~\eqref{eq:i_R}, respectively.

\begin{question}[Equivalent to Question~\ref{question:main_bcd_ideal}]
\label{question:main_bcd_RCL}
    Does the construction $RCL( B(X))$ provide a
  bc-domain representation of the
  given complete metric space $X$ via the canonical embedding $i_{RB}$? Equivalently, is the embedding
  \begin{equation}
    \label{eq:i_RB}
    \left\{
      \begin{array}{rl}
        i_{RB} := i_R \circ i_B: & X \to RCL( B(X)),\\
        & x \mapsto \lowerSet (x, 0)
    \end{array}
    \right.
  \end{equation}
  a homeomorphism between $X$ and $\mathrm{Max}( RCL( B(X)))$, for any given complete metric space $X$?
\end{question}

In light of the isomorphism of
$\mathrm{RId}( F_CB_0, \ll_{H_C})$ and
$RCL(
B(X))$~\parencite[Theorem~3.5]{Yuan_Kou:Consistent_Hoare_powerdomains:2014}, in what follows, we will choose to state our results in terms of $i_{RB}$ or $i_{HB}$, interchangeably, depending on which formulation leads to a more straightforward proof.

\begin{proposition}
  \label{prop:i_RB_x_maximal}
Assume that $(X,d)$ is a complete metric space. Then:
\begin{equation*}
 \forall x \in X: \quad i_{RB}(x) = \lowerSet (x, 0) \in \mathrm{Max}( RCL( B(X))).
\end{equation*}
\end{proposition}

\begin{proof}
  Choose a formal ball $(y,s) \in B(X)$ such that $( y, s) \not
  \sqsubseteq (x, 0)$, which implies $d(y,x) > s$. Choose $\epsilon \defeq (d(y,x)-s) / 4$. Also, note that, since $( x, 0)$ is a maximal element in $B(X)$,
  we have $ ( x, 0) \not \sqsubseteq ( y, s)$ as well. Hence, we define two Scott open sets $O_x, O_y \subseteq B(X)$ by $O_x \defeq \twoheaduparrow (x, \epsilon)$ and $O_y \defeq \twoheaduparrow (y, s + \epsilon)$. The two open sets are disjoint, {\ie}, $O_x
  \cap O_y = \emptyset$, and they separate $( x, 0)$ and $( y, s)$.
     
  As such, there exist two formal balls $( x', r'), (y', s') \in B(X)$
  such that $O_x \ni ( x', r') \ll ( x, 0)$ and $ O_y \ni ( y', s')
  \ll ( y, s)$, which means that $ (x', r')$ and $( y', s')$ are not
  consistent.

  In other words, no other element $( y, s) \not \sqsubseteq (x, 0)$
  may be added to $\lowerSet (x, 0)$ to obtain a larger relatively
  consistent Scott closed subset of $B( X)$. To see why, assume that $\lowerSet (x, 0) \subset A$, with $A$ relatively consistent and Scott closed. Choose $( y, s) \in A \setminus \lowerSet (x,0)$. Since $A$ is a lower set, then $(y', s') \in A$. On the other hand, $( x', r') \in A$, because $( x', r') \in \lowerSet (x,0) \subseteq A$. This is in contradiction with the fact that $A$ is relatively consistent.
  
  Thus, $\lowerSet (x,
  0)$ must be maximal.
\end{proof}

\begin{theorem}  \label{thm:dense_embedding_into_Max}
  Let $X \neq \emptyset$ be a complete metric space. The embedding $i_{RB}$ defined in~\eqref{eq:i_RB} is a homeomorphism
  between $X$ with the metric topology and a dense subset of $\mathrm{Max}( RCL( B(X)))$. In particular, $X$ is homeomorphic to a dense subset of $RCL( B(X))$.
\end{theorem}

\begin{proof}
The fact that $i_{RB}$ is a homeomorphism between $X$ and $i_{RB}(X)$ is deduced
  from~\parencite[Theorem~13]{Edalat_Heckmann:computational_model_metric_spaces:1998} and~\parencite[Theorem~3.3]{Yuan_Kou:Consistent_Hoare_powerdomains:2014}. As $RCL( B(X))$ is a dcpo, by Zorn's lemma, every element in $RCL( B(X))$ lies below a maximal element. On the other hand, from Proposition~\ref{prop:i_RB_x_maximal}, we know that $i_{RB}(X) \subseteq \mathrm{Max}( RCL( B(X)))$. As such, $i_{RB}(X)$ being dense in $\mathrm{Max}( RCL( B(X)))$ is equivalent to $i_{RB}(X)$ being dense in $RCL( B(X))$. Hence, we prove the latter.

  Take any finite consistent
  $F := \{ b_1, \ldots, b_n\} \subseteq_f B(X)$, and let $W_F$ be the
  basic open set defined in~\eqref{eq:W_F}. If $W_F \neq \emptyset$,
  then we take any relatively consistent Scott closed set $A \in W_F$,
  {\ie}, we have $F \subseteq \twoheaddownarrow A$. This means that:
  \begin{equation}
    \label{eq:b_prime_i_def}
    \forall 1 \leq i \leq n: \exists b'_i \in A: \quad b_i \ll b'_i.
  \end{equation}
  Since $B(X)$ is a continuous domain, and $A$ is Scott closed (hence,
  a lower set), by the interpolation property, we have:
  \begin{equation}
    \label{eq:c_i_def}
    \forall i \in \{ 1, \ldots, n \}: \exists c_i \in A: \quad b_i \ll
    c_i \ll b'_i.
  \end{equation}  
  If we let $G := \{ c_1, \ldots, c_n \}$, then from~\eqref{eq:b_prime_i_def} and~\eqref{eq:c_i_def} we deduce that
  $G \subseteq \twoheaddownarrow A$. As $A \in RCL( B(X))$, the finite
  set $G$ must be consistent, {\ie}:
  \begin{equation*}
    \exists x_0 \in X : \forall 1 \leq i \leq n: \quad c_i \sqsubseteq
    (x_0, 0),
\end{equation*}  
which implies that:
\begin{equation*}
  \forall 1 \leq i \leq n: \quad b_i \ll ( x_0, 0).
\end{equation*}
Hence, $\lowerSet (x_0, 0) \in W_F$.
\end{proof}

\subsection{Densely Injective Property}
\label{subsec:Densely_Injective_Property}

It is well-known that bc-domains (with their Scott topologies)
coincide with densely injective $T_0$
spaces~\parencite[Proposition~II-3.11]{Gierz_et_al:ContinuousLattices:2003}. Hence,
for any bc-domain $D$, Theorem~\ref{thm:dense_embedding_into_Max}
provides a way of extending any continuous $f: X \to D$ to a
continuous $f^* : RCL( B(X)) \to D$. The general formulation of $f^*$,
sometimes called the envelope of $f$, is as
follows~\parencite[Proposition~II-3.9]{Gierz_et_al:ContinuousLattices:2003}:

\begin{equation*}
  \forall A \in RCL( B(X)): \quad f^*(A) = \join \left \{ \meet f(
  i_{RB}^{-1}( O)) \mid A \in O, \text{and $O$ open in $RCL(B(X))$} \right \}.
\end{equation*}
Hence:
\begin{equation*}
  \forall A \in RCL( B(X)): \quad f^*(A) = \join \left \{ \meet f(
  i_{RB}^{-1}( W_F)) \mid F \subseteq \twoheaddownarrow A, \text{and
    $F$ finite consistent subset of $B(X)$} \right \}.
\end{equation*}
\noindent
In particular, we have:
\begin{equation*}
  \forall x \in X: \quad f^*( \lowerSet (x, 0)) = \join \left \{ \meet f(
  i_{RB}^{-1}( W_F)) \mid F = (b_1, \ldots, b_n), \forall 1 \leq i
  \leq n: b_i \ll (x, 0) \right \}.
\end{equation*}
Note that:
\begin{align*}
  i_R^{-1}(W_F) =& \{ b \in B(X) \mid F \subseteq \twoheaddownarrow
                   \lowerSet b\}\\
  =& \{ b \in B(X) \mid \forall b_i \in F: b_i \ll b\}.
\end{align*}
Hence:
\begin{equation*}
  i_{RB}^{-1}(W_F) = \{ y \in X \mid \forall b_i \in F: b_i \ll (y, 0)\}.
\end{equation*}

Intuitively $f^*( \lowerSet( x,0))$ is evaluated using the finite consistent sets of formal balls which contain $x$ in the `interior of
their formal intersection', {\ie}:
\begin{enumerate}
\item For each finite consistent set
  $F := (b_1, \ldots, b_n) \subseteq B(X)$ for which $\forall 1 \leq i
  \leq n: b_i \ll ( x, 0)$, we evaluate:
  \begin{equation*}
   D_F := f(\{ y \in X \mid \forall b_i
  \in F: b_i \ll (y, 0)\}) \subseteq D.
\end{equation*}

  \item Then, we evaluate the meet of each such set $d_F := \meet D_F
    \in D$.

  \item Finally, we evaluate the join of all such $d_F$, \ie
    \begin{equation*}
     \join \Big \{ d_F \mid \text{$F := (b_1, \ldots, b_n) \subseteq B(X)$ is a
      finite consistent set 
      for which $\forall 1 \leq i \leq n: b_i \ll ( x, 0)$} \Big \}. 
    \end{equation*}
\end{enumerate}

\section{BC-Domain Representability}
\label{sec:bc_dom_rep}

 From Theorem~\ref{thm:dense_embedding_into_Max} and Proposition~\ref{prop:eta_way_below_abs_basis}(\ref{item:eta_way_below_Phi_iso}), it follows that $i_{HB}$ (defined in~\eqref{eq:i_HB}) is a homeomorphism between $X$ and a dense subset of $\mathrm{Max}( \mathrm{RId}( F_CB_0, \ll_{H_C}))$. To
address Question~\ref{question:main_bcd_ideal}, we must show that every maximal rounded ideal of the abstract basis $( F_CB_0, \ll_{H_C})$ is the image of a point $x \in X$ under $i_{HB}$.

For every rounded ideal $I \in \mathrm{RId}( F_CB_0, \ll_{H_C})$, we define the set of its formal ball upper bounds $S_I$ as follows:
\begin{equation*}
    S_I \defeq \{ \beta \in B(X) \mid \forall F \in I, \forall B \in F: B \sqsubseteq \beta \}.
\end{equation*}

\begin{proposition}
\label{prop:I_upper_bounds_way_below}
    Let $X$ be a complete metric space and $I \in \mathrm{RId}( F_CB_0, \ll_{H_C})$. If $S_I \neq \emptyset$, then:
    \begin{equation*}
        \forall \beta \in S_I: \quad I \subseteq \{ F \in F_CB_0 \mid F \subseteq \twoheaddownarrow  \beta \}.
    \end{equation*}
    In particular, $\forall (x,0) \in S_I: I \subseteq i_{HB}(x)$.
\end{proposition}

\begin{proof}
In any poset $P$, for any three elements $a,b,c \in P$, we have $a \ll b \sqsubseteq c \implies a \ll c$. Since the ideal $I$ is rounded, {\ie}, $\forall F \in I. \, \exists F' \in I: F \ll_{H_C} F'$, we infer $\forall \beta \in S_I, \forall F \in I, \forall B \in F: \  B \ll \beta$.
\end{proof}

\begin{corollary}
\label{cor:I_maximal_S_I_singleton}
 Let $X \neq \emptyset$ be a complete metric space and $I \in \mathrm{RId}( F_CB_0, \ll_{H_C})$. If $I$ is maximal and $S_I \neq \emptyset$, then:
 \begin{equation*}
     \exists x_0 \in X: S_I = \{ (x_0, 0) \} \wedge I=i_{HB}(x_0).
 \end{equation*}    
\end{corollary}

\begin{proof}
Assume that $S_I \neq \emptyset$. We consider the following cases:
\begin{enumerate}[(1)]
    \item For some $y\in X$ and $r > 0$, we have $( y, r) \in S_I$. By Proposition~\ref{prop:I_upper_bounds_way_below}, we have:
    \begin{equation*}
        I \subseteq \{ F \in F_CB_0 \mid F \subseteq \twoheaddownarrow  (y,r)) \} \subset i_{HB}(y),
    \end{equation*}
    {\ie}, $I$ is a proper subset of the maximal ideal $i_{HB}(y)$. The second subset inclusion is indeed strict. Note that $(y,0) \not \sqsubseteq (y,r)$, so by continuity, there must exist some $b_0 \in B_0$ such that $b_0 \ll (y,0)$ and $b_0 \not \ll (y,r)$. As such, $\{b_0\} \in i_{HB}(y)$ but $\{ b_0 \} \notin \{ F \in F_CB_0 \mid F \subseteq \twoheaddownarrow  (y,r)) \}$. Hence, $I$ cannot be maximal.

    \item For distinct $x\neq y \in X$, we have $\{ (x,0), (y,0) \} \subseteq S_I$. Again, by Proposition~\ref{prop:I_upper_bounds_way_below}, we must have $I \subseteq i_{HB}(x)$ and $I \subseteq i_{HB}(y)$. Since $i_{HB}$ is injective, this implies that $I$ is a subset of two distinct maximal rounded ideals $i_{HB}(x)$ and $i_{HB}(y)$. Hence, $I$ cannot be maximal.    
\end{enumerate}
As such, the only possible case is that $S_I$ is a singleton of the form $S_I=\{ (x_0, 0)\}$ for some $x_0 \in X$. By Proposition~\ref{prop:I_upper_bounds_way_below}, we must have $I \subseteq i_{HB}(x_0)$. As $I$ is assumed to be maximal, we must have $I = i_{HB}(x_0)$.
\end{proof}

\begin{theorem}
    \label{thm:FIP_iff_homeo}
    Assume that $X\neq \emptyset$ is a complete metric space and $B_0 \subseteq B(X)$ is a basis for the continuous domain $B(X)$ of formal balls of $X$. The map
      \begin{equation*}
      i_{HB} : X \to \mathrm{RId}( F_CB_0, \ll_{H_C})
      \end{equation*}
      is a homeomorphism between $X$ (with the metric topology) and $\mathrm{Max}( \mathrm{RId}( F_CB_0, \ll_{H_C}))$ if and only if $X$ satisfies the FIP of closed balls.
\end{theorem}

\begin{proof}
The choice of an arbitrary basis $B_0 \subseteq B(X)$---as opposed to, say, the specific $B_0$ from~\eqref{eq:B_0}---is justified by Proposition~\ref{prop:RId_Base_Independent}, and any such basis must contain $\bot$, because $\twoheaddownarrow \bot = \{ \bot \}$. Furthermore, recall that, by the FCP-FIP Lemma (Lemma~\ref{lemma:FCP_FIP}), FIP of closed balls is equivalent to the FCP of formal balls.
\begin{description}
    \item[$(\impliedby)$] Assume that $I$ is any element in $\mathrm{Max}( \mathrm{RId}( F_CB_0, \ll_{H_C}))$, {\ie}, a maximal rounded ideal of $( F_CB_0, \ll_{H_C})$, and consider the family $A \defeq \{ \beta \in B(X) \mid \exists F \in I: \beta \in F\}$. Take any finite subset $\{ \beta_1, \ldots, \beta_n\} \subseteq_f A$. For every $1 \leq i \leq n$, there exists $F_{j_i} \in I$ such that $\beta_i \in F_{j_i}$ (with possible repetitions in the indices $j_i$). The rounded ideal $I$ is directed. Therefore, $\{ F_{j_i} \mid 1 \leq i \leq n\}$ is consistent, {\ie}, for some (consistent) $G \in I$, we have:
    \begin{equation*}
        \forall 1 \leq i \leq n: F_{j_i} \ll_{HC} G.
    \end{equation*}
    As such, any upper bound of $G$ must bound every $\beta_i$, which implies that $\{ \beta_1, \ldots, \beta_n\}$ is consistent.

Hence, every finite subset of $A$ is consistent. Since $X$ has the FCP of formal balls, the family $A$ must be consistent, which implies that $S_I \neq \emptyset$. By Corollary~\ref{cor:I_maximal_S_I_singleton}, we must have $S_I = \{ (x_0,0) \}$ and $I = i_{HB}(x_0)$, for some $x_0 \in X$. Hence,
  $i_{HB}$ is a homeomorphism between $X$ and
  $\mathrm{Max}( \mathrm{RId}( F_CB_0, \ll_{H_C}))$.

 \item[$(\implies)$]  For an arbitrary index set $K$, let  $A \defeq \{ \beta_k \in B(X) \mid k \in K \}$ be a set of formal balls, every finite subset of which is consistent. Our aim is to show that the family $A$ is consistent. If $A=\emptyset$, then it is trivially consistent. So, in the remainder of the proof, we assume that $A\neq \emptyset$.

For each $k \in K$, define $B_k \defeq B_0 \cap \twoheaddownarrow \beta_k$ and let ${\cal B} \defeq \bigcup_{k \in K} B_k$ denote the set of all basis elements in $B_0$ that approximate some formal ball  $\beta \in A$. Let ${\cal F} \defeq P^+_f( {\cal B})$ denote the set of non-empty finite subsets of ${\cal B}$. Since every finite subset of $A$ is consistent, we obtain ${\cal F} \subseteq F_C B_0$, {\ie}, every element of ${\cal F}$ is consistent.

By an application of the interpolation property (Lemma~\ref{lemma:interpolation}), we can verify that ${\cal F}$ is directed and $\twoheaddownarrow {\cal F} \in  \mathrm{RId}( F_CB_0, \ll_{H_C}) $ is a rounded ideal. To that end, assume that $F, F' \in {\cal F}$ with $F \defeq \{ b_1, \ldots, b_n\}$ and $F' \defeq \{ b_{n+1}, \ldots, b_m\}$, for some $n,m \in \N$ satisfying $1 \leq n < m$. For each $i \in \{ 1, \ldots, m \}$, there exists $k_i \in K$ such that $b_i \in B_{k_i}$, {\ie}, $b_i \in B_0$ and $b_i \ll \beta_{k_i}$. Via the interpolation property, we obtain:
\begin{equation*}
    \forall i \in \{ 1, \ldots, m \}: \exists c_i \in B_0: b_i \ll c_i \ll \beta_{k_i}.
\end{equation*}
Define $G \defeq \{ c_1, \ldots, c_m \} \in {\cal F}$. As such, we have $F \ll_{H_C} G$ and $F' \ll_{H_C} G$, so ${\cal F}$ is indeed directed. The fact that $\twoheaddownarrow {\cal F}$ is a rounded ideal then follows immediately.

By an application of Zorn's lemma, we let $I_{\mathrm{max}} \in \mathrm{Max}( \mathrm{RId}( F_CB_0, \ll_{H_C}))$ be a maximal rounded ideal above $\twoheaddownarrow {\cal F}$, {\ie}, $\twoheaddownarrow {\cal F} \subseteq I_{\mathrm{max}}$. By assumption of $i_{HB}$ being surjective, we must have $\exists x_0 \in X: I_{\mathrm{max}} = i_{HB}(x_0)$, which implies that $\forall k \in K, \forall b \in B_k: b \sqsubseteq (x_0,0)$. This, in turn, implies that $\forall k \in K: \beta_k = \join B_k \sqsubseteq (x_0,0)$. Hence, $(x_0, 0)$ is an upper bound of $A$. \qedhere
\end{description}
\end{proof}

Via Proposition~\ref{prop:separable_FIP_countable_FIP}, for separable complete metric spaces $X$, we can weaken the condition to $X$ satisfying the \emph{countable} FIP of closed balls:

\begin{corollary}
\label{cor:sep_Banach_countable_FIP_iff_homeo}
      Assume that $X$ is a separable complete metric space and $B_0 \subseteq B( X)$ is a countable basis for the $\omega$-continuous domain $B(X)$ of formal balls of $X$. The map
      \begin{equation*}
      i_{HB} : X \to \mathrm{RId}( F_CB_0, \ll_{H_C})
      \end{equation*}
      is a homeomorphism between $X$ and $\mathrm{Max}( \mathrm{RId}( F_CB_0, \ll_{H_C}))$ if and only if $X$ satisfies the countable FIP of closed balls.   
\end{corollary}

\begin{proof}
    Follows from Theorem~\ref{thm:FIP_iff_homeo} and Proposition~\ref{prop:separable_FIP_countable_FIP}.
\end{proof}

\begin{corollary}  
\label{cor:compact_ball_metric_implies_homeo}
  Assume that $X$ is a complete metric space whose closed balls are compact. Then, $i_{HB}$ is a homeomorphism between $X$ and $\mathrm{Max}( \mathrm{RId}( F_CB_0, \ll_{H_C}))$.   
\end{corollary}

\begin{proof}
    This follows from Theorem~\ref{thm:FIP_iff_homeo} and the fact that every metric space with compact closed balls has the FIP of closed balls.
\end{proof}

\begin{remark}[Compact Metric Spaces]    Corollary~\ref{cor:compact_ball_metric_implies_homeo} provides a positive answer to Question~\ref{question:main_bcd_ideal} for all compact metric spaces, including finite discrete spaces, compact intervals $[a,b]$, compact manifolds, the Cantor space, and the Hilbert cube. Nonetheless, for any compact metric space $X$---in fact, for any locally compact Hausdorff space $X$---there is a simpler alternative given by the bc-domain of the non-empty compact subsets of $X$ ordered by superset relation, called the \emph{upper space} of $X$~\parencite[Section~3]{Edalat95:DT-fractals}, lifted with a bottom element when $X$ is not compact. As such, our construction becomes more relevant in practice when dealing with non-locally-compact spaces such as infinite-dimensional Banach spaces.
\end{remark}

As a corollary of Theorem~\ref{thm:FIP_iff_homeo}, we obtain a positive answer to Question~\ref{question:main_bcd_ideal} for an important class of Banach spaces:
   
\begin{corollary}
  \label{cor:dual_implies_homeo}
  Assume that $X$ is a dual Banach space. Then, $i_{HB}$ is a homeomorphism between $X$ and $\mathrm{Max}( \mathrm{RId}( F_CB_0, \ll_{H_C}))$.   
\end{corollary}

\begin{proof}
Follows from Theorem~\ref{thm:FIP_iff_homeo}
 and Lemma~\ref{lemma:dual_implies_FIP}.
\end{proof}

\begin{remark}
In Theorem~\ref{thm:FIP_iff_homeo}, we have related bc-domain representability of a Banach space $X$ (with respect to our construction) to FIP of closed balls, which is a geometric property. Many variants of the FIP of closed balls have been studied in the functional analysis literature. Most notably, \textcite[Theorem~5.9]{lindenstrauss:Extension_compact_operators:1964} characterized Banach spaces $X$ satisfying the FIP of closed balls in terms of existence of norm-$1$ projections to $X$ from spaces $Y$ lying between $X$ and its bidual $X''$ satisfying $\dim(Y/X) \leq 1$.
\end{remark}

\begin{remark}
    In view of Examples~\ref{example:FIP_not_topological_metric} and \ref{example:FIP_not_topological_Banach}, the representability characterized by Theorem~\ref{thm:FIP_iff_homeo} depends on the metric structure and, for Banach spaces, need not be preserved even under equivalent renorming. In practice, the Banach spaces that we work with, such as $\ell^\infty$, have a canonical norm which satisfies the FIP of closed balls, and renorming these spaces with non-canonical norms which do not have the FIP of closed balls has little practical use.
\end{remark}

Theorem~\ref{thm:FIP_iff_homeo} provides a positive answer to Question~\ref{question:main_bcd_ideal} for a large class of
  Banach spaces of practical importance, including:

  \begin{enumerate}[(1)]
  \item Dual spaces, such as all Euclidean spaces $\R^n$, Hilbert spaces, and reflexive Sobolev spaces $W^{k,p}$ (with $p \in (1,\infty)$) that are ubiquitous in areas such as PDEs.
    \item Some non-dual spaces, such as $L^1(\mu)$~\parencite[Page~60]{lindenstrauss:Extension_compact_operators:1964}.
  \end{enumerate}

There are, however, certain non-dual spaces $X$ for which $i_{HB}$ is not a homeomorphism. For instance, from Theorem~\ref{thm:FIP_iff_homeo} and Examples~\ref{example:c0_not_FIP} and \ref{example:C_0_1_not_FIP}, we deduce that for the non-dual spaces $c_0$ and $C([0,1])$, the map $i_{HB}$ is not a homeomorphism.

\begin{remark}
In a metric space that satisfies the FIP of closed balls, every nested sequence of closed sets obtained as intersections of finitely many consistent closed balls has non-empty intersection. This bears some resemblance to conditions arising in  domain representability via Choquet-type games (see, {\eg}, \parencite{Bennett_et_al:Choquet:2008,Yengulalp:Choquet:2016}), where the existence of suitable strategies yields non-emptiness of intersections of decreasing sequences of open sets. We are not aware if a direct link exists between the two approaches.
\end{remark}

\section{Effective Structure}
\label{sec:effective_structure}

While our method does not provide a bc-domain model for all complete metric spaces, from~\parencite[Corollary~5.2]{Kopperman_Kunzi_Waszkiewicz:bc_Domain_models:2004}, we know that every complete metric space is bc-domain
  representable. Although this is presented as an existence result in~\parencite[Corollary~5.2]{Kopperman_Kunzi_Waszkiewicz:bc_Domain_models:2004}, a description of the bc-domain can be extracted from the content of~\parencite{Kopperman_Kunzi_Waszkiewicz:bc_Domain_models:2004,Kunzi:cocompactness:2003,Ciesielski_Flagg_Kopperman:Polish:2002}, but it depends on a family of closed sets which, in general, is only shown to exist (see Section~\ref{subsubsec:bc-domain-rep}). Our construction is explicit and, we believe, significantly simpler than the one in~\parencite[Corollary~5.2]{Kopperman_Kunzi_Waszkiewicz:bc_Domain_models:2004}, and we can lift functions from a complete metric space $X$ to the bc-domain $RCL( B(X))$ in a more intuitive manner, as presented in Section~\ref{subsec:Densely_Injective_Property}. Furthermore, our construction leads directly to (weakly) effectively given domains, whereas no effective structure is known for the constructions of~\parencite{Kopperman_Kunzi_Waszkiewicz:bc_Domain_models:2004,Kunzi:cocompactness:2003,Ciesielski_Flagg_Kopperman:Polish:2002}.

\subsection{Separable Complete Metric Spaces and Weakly Effective Structures}

Assume that $X \neq \emptyset$ is a complete metric space, $X_0 \subseteq X$ is a dense subset of $X$, and $B_0 \defeq (X_0 \times \Q_{>0})\cup \{\bot\} \subseteq B(X)$, which is a basis for the domain $B(X)$ of formal balls. Let $\eta : F_CB_0 \to \mathrm{RId}( F_CB_0, \ll_{H_C})$ be the map from~\eqref{eq:eta}. Hence, $\eta( F_CB_0)$ is a basis for the domain $\mathrm{RId}( F_CB_0, \ll_{H_C})$ and, by Proposition~\ref{prop:eta_way_below_abs_basis}(\ref{item:eta_way_below_abs_bas}), we have $\eta(F) \ll \eta(G)$ if and only if $F \ll_{H_C} G$.

By Proposition~\ref{prop:basis_sub_sup}, we can remove the elements of the basis that do not approximate any other element. Let us define the set of \emph{strongly consistent} elements of $F_C B_0$ by:
  \begin{equation}
  \label{eq:F_SC_B0}
      F_{\mathit{SC}} B_0 \defeq \Big\{ F \in F_C B_0 \mid \twoheaduparrow \eta(F) \neq \emptyset 
      \Big \}.
  \end{equation}

\begin{proposition}
\label{prop:strongly_consistent}
$\forall F \in F_C B_0: \quad \twoheaduparrow \eta(F) \neq \emptyset \iff \exists x \in X_0, r \in \Q_{> 0}: F \ll_{H_C} \big \{ (x, r) \big \}.$    
\end{proposition}
  
\begin{proof}
    The ($\impliedby$) direction is immediate. For the ($\implies$) direction, we note that whenever $F \ll_{H_C} G$ for some $G \in F_C B_0$, and $(y,t)$ is an upper bound of the consistent set $G$, we have $F \ll_{H_C} \big \{ (y, 0) \big \}$. The case of $F = \{ \bot \}$ is immediate. Furthermore, if $\{ \bot \} \subset F$, then we can simply remove the bottom element and consider $F \setminus \{ \bot \}$. Therefore, the only case that requires analyzing is when for some $y \in X$, we have $F = \{ ( x_i , r_i) \mid 1 \leq i \leq n \} \ll_{H_C} \big \{ (y, 0) \big \}$, {\ie}, $\forall 1 \leq i \leq n: d( x_i, y) < r_i$. We define
    \begin{equation*}
        \rho \defeq \frac{\min \{ r_i - d( x_i, y) \mid 1 \leq i \leq n \}}{4} > 0,
    \end{equation*}
    and let $r\in (0, \rho]$ be a rational number. Since $X_0$ is dense in $X$, there exists $x \in X_0$ such that $d( y, x) < r$. By using the triangle inequality, it can be shown that   
    $F \ll_{H_C} \big \{ (x, r) \big \}$.
\end{proof}

If $X$, as a metric space, has an effective structure (Definition~\ref{def:computable_metric_space}), then the set $F_{\mathit{SC}} B_0$ can be recursively enumerated. In fact, an effective structure on $X$ is sufficient to impose a weakly effective structure on the domain $\mathrm{RId}( F_CB_0, \ll_{H_C})$.

\begin{theorem}[Weakly Effective Structure]
\label{thm:weakly_effective}
    Let $( X, d, (\alpha_i)_{i \in \N})$ be a computable metric space such that $(X, d)$ is complete. If we take
    \begin{equation*}
        B_0 \defeq \Big( \{ \alpha_i \}_{i \in \N} \times \Q_{> 0} \Big) \cup \{ \bot \}    
    \end{equation*}
    as the countable basis for the domain $B(X)$ of formal balls, then the domain $\mathrm{RId}( F_CB_0, \ll_{H_C})$ admits a weakly effective structure. If, in addition, $X$ has the FIP of closed balls, then $\mathrm{RId}( F_CB_0, \ll_{H_C})$ is a weakly effectively given bc-domain representation of $X$.
\end{theorem}

\begin{proof}
We take $X_0 \defeq \{ \alpha_i \}_{i \in \N}$ as the countable dense subset of $X$. By Propositions~\ref{prop:basis_sub_sup} and~\ref{prop:strongly_consistent}, it suffices to provide an effective structure on the set $F_{\mathit{SC}} B_0$ of strongly consistent elements from~\eqref{eq:F_SC_B0}. For any strongly consistent element $F \in F_{\mathit{SC}} B_0$, we can find a formal ball $(x,r) \in X_0 \times \Q_{> 0}$ such that $F \ll_{H_C} \{ (x, r) \}$ by effectively enumerating the countable set $X_0 \times \Q_{> 0}$ and testing the elements in parallel.

Hence, assume that $\{ F_i \}_{i \in \N}$ is an effective enumeration of the set $F_{\mathit{SC}} B_0$. We must show that the set
\begin{equation*}
    T \defeq \{ (i,j) \in \N^2 \mid \eta(F_i) \ll \eta(F_j)\}
\end{equation*}
is recursively enumerable. By Proposition~\ref{prop:eta_way_below_abs_basis}, we have
\begin{equation*}
    T  = \{ (i,j) \in \N^2 \mid F_i \ll_{H_C} F_j \}.
\end{equation*}
So, assume that $F_i = \{ (x^{(i)}_k, r^{(i)}_k) \mid 0 \leq k \leq k_i \}$ and $F_j = \{ (x^{(j)}_k, r^{(j)}_k) \mid 0 \leq k \leq k_j\}$. To decide whether $F_i \ll_{H_C} F_j$, for each $0 \leq k \leq k_i$, we must find a $0 \leq k' \leq k_j$ such that $( x^{(i)}_k, r^{(i)}_k) \ll ( x^{(j)}_{k'}, r^{(j)}_{k'})$, which, by equation~\eqref{eq:formal_ball_way_below}, is equivalent to $d( x^{(i)}_k, x^{(j)}_{k'}) < r^{(i)}_k - r^{(j)}_{k'}$. By computability of the distance function $d$ and the fact that $r^{(i)}_k$ and $r^{(j)}_{k'}$ are rational numbers, we infer that $F_i \ll_{H_C} F_j$ is semi-decidable.
\end{proof}

The following theorem characterizes weak effectiveness in terms of upper semi-computability of the metric and gives a converse under full effectiveness, provided that the basis enumeration is tied to the dense sequence $(\alpha_i)_{i\in\N}$. The conditions on $(F_k)_{k\in\N}$ and $\sigma$ below express this, and they are met by the enumeration constructed in the proof of Theorem~\ref{thm:weakly_effective}, with $\{\bot\}$ listed first.

\begin{theorem}
\label{thm:converse_weakly_effective}
Let $(X,d)$ be a complete metric space, $(\alpha_i)_{i\in\N}$ a dense sequence in $X$, $B_0 \defeq (\{\alpha_i\}_{i\in\N}\times\Q_{>0})\cup\{\bot\}$, and $\D \defeq \mathrm{RId}(F_CB_0,\ll_{H_C})$. Let $(F_k)_{k\in\N}$ be a sequence in $F_CB_0$ with $F_0=\{\bot\}$ such that $\{\eta(F_k) \mid k\in\N\}$ is a basis of $\D$, $F_k$ is computable from $k$ (coding $(\alpha_i,q)$ by $(i,q)$), and $F_{\sigma(i,q)}=\{(\alpha_i,q)\}$ for some computable map $\sigma$. With respect to the enumeration $(\eta(F_k))_{k\in\N}$:
\begin{enumerate}[(i)]
    \item $\D$ is weakly effectively given if and only if the set $U_d \defeq \{(m,n,c)\in\N^2\times\Q_{>0} \mid d(\alpha_m,\alpha_n)<c\}$ is recursively enumerable;
    \item if $\D$ is effectively given, then $(X,d,(\alpha_i)_{i\in\N})$ is a computable metric space.
\end{enumerate}
\end{theorem}

\begin{proof}
As in the proof of Theorem~\ref{thm:weakly_effective}, $\eta(F_k)\ll\eta(F_\ell)$ if and only if $F_k\ll_{H_C}F_\ell$, and, by~\eqref{eq:formal_ball_way_below}, $(\alpha_i,q)\ll(\alpha_j,p)$ if and only if $d(\alpha_i,\alpha_j)<q-p$.

\begin{enumerate}[(i)]
    \item For the ($\implies$) direction, note that for all $(m,n,c)\in\N^2\times\Q_{>0}$, we have $(m,n,c)\in U_d$ if and only if $\eta(F_{\sigma(m,1+c)})\ll\eta(F_{\sigma(n,1)})$. For the ($\impliedby$) direction, we have $F_k\ll_{H_C}F_\ell$ holds if and only if every $\beta\in F_k$ is way-below some $\gamma\in F_\ell$. Here, $\bot\ll \gamma$ always holds, $\beta\ll\bot$ holds only for $\beta=\bot$, and $(\alpha_i,q)\ll(\alpha_j,p)$ if and only if $q>p$ and $(i,j,q-p)\in U_d$. As $F_k$ and $F_\ell$ are finite and computable from $k$ and $\ell$, the relation $F_k\ll_{H_C}F_\ell$ is semi-decidable.

\item Let $\Comp$ be as in Definition~\ref{def:eff_given}, and, for $m,n\in\N$ and $r,s\in\Q_{>0}$, let $S\defeq\{\sigma(m,r),\sigma(n,s)\}$.

\begin{enumerate}[(a)]
    \item \label{item:d_Strong_S} $d(\alpha_m,\alpha_n)<r \implies \Strong(S)$. This is because, for $q\in\Q_{>0}$ with $q<\min\{s,\,r-d(\alpha_m,\alpha_n)\}$, both $(\alpha_m,r)$ and $(\alpha_n,s)$ are way-below $(\alpha_n,q)$, so both elements indexed by $S$ are way-below $\eta(F_{\sigma(n,q)})$.

    \item $\Weak(S) \implies d(\alpha_m,\alpha_n)\le r+s$. To prove this, let $I\in\D$ be an upper bound of the elements indexed by $S$, and let $\epsilon\in\Q_{>0}$. Then $\{(\alpha_m,r+\epsilon)\}\in\eta(\{(\alpha_m,r)\})\subseteq I$, and likewise $\{(\alpha_n,s+\epsilon)\}\in I$. As $I$ is directed, for some $G\in I$, we have:
    \begin{equation*}
        \{(\alpha_m,r+\epsilon)\} \ll_{H_C} G \wedge \{(\alpha_n,s+\epsilon)\} \ll_{H_C} G.
    \end{equation*}    
    The consistent set $G$ contains elements other than $\bot$, so it has an upper bound $(z,t)$, hence also $(z,0)$. Thus, $d(\alpha_m,z)<r+\epsilon$ and $d(\alpha_n,z)<s+\epsilon$, so $d(\alpha_m,\alpha_n)<r+s+2\epsilon$.
\end{enumerate}
Hence, $\neg\Comp(S)$ implies $d(\alpha_m,\alpha_n)\ge r$, and $\Comp(S)$ implies $d(\alpha_m,\alpha_n)\le r+s$. Given $k\in\N$, let $\epsilon\defeq 2^{-(k+1)}$ and let $j\ge 1$ be the least number such that $\Comp(\{\sigma(m,j\epsilon),\sigma(n,\epsilon)\})$ holds, which exists by~(a). Then, $(j-1)\epsilon\le d(\alpha_m,\alpha_n)\le(j+1)\epsilon$, so $|j\epsilon-d(\alpha_m,\alpha_n)|<2^{-k}$, and $j\epsilon$ is computed uniformly in $m$, $n$, and $k$. \qedhere
\end{enumerate}
\end{proof}

\subsection{Hilbert Spaces and Effective Structures}

While for computable complete metric spaces (including computable Banach spaces) we can guarantee only a weakly effective structure (Theorem~\ref{thm:weakly_effective}), on separable Hilbert spaces, the domain $\mathrm{RId}( F_CB_0, \ll_{H_C})$ admits an effective structure. If $X$ is a Hilbert space and $V \subseteq X$ is a finite-dimensional subspace (in fact, any closed subspace) then there exists a (unique) projection $P : X \to V$ with $\| P \| \leq 1$. This property, which is crucial  in obtaining an effective structure, fails in general Banach spaces.

\begin{proposition}    
\label{prop:hilbert_projection}
Let $X$ be a Hilbert space and let
$\{\cb(x_1,r_1),\ldots,\cb(x_n,r_n)\}$ be a finite set of closed balls whose
centres lie in a finite-dimensional subspace $V \subseteq X$. Then
\begin{equation*}
  \bigcap_{i=1}^n \cb(x_i,r_i) \neq \emptyset \iff 
  \Big( \bigcap_{i=1}^n \cb(x_i,r_i) \Big)  \cap V \neq \emptyset.    
\end{equation*}
\end{proposition}

\begin{proof}
The $(\impliedby)$ direction is immediate.  For the $(\implies)$ direction, let
$P \colon X \to V$ be the orthogonal projection onto $V$.  For any
$y \in \bigcap_{i=1}^n \cb(x_i,r_i)$, since $x_i \in V$,
\begin{equation*}
  \|Py - x_i\|
  \;=\; \|P(y - x_i)\|
  \;\leq\; \|y - x_i\|
  \;\leq\; r_i.
\end{equation*}
Therefore, $Py \in \Big( \bigcap_{i=1}^n \cb(x_i,r_i) \Big) \cap V$.
\end{proof}

As pointed out before, our construction is more relevant when the space $X$ is not locally-compact. Hence, we first focus on the infinite-dimensional case. All separable infinite-dimensional Hilbert spaces are  isometrically isomorphic to $\ell^2$~\parencite[Chapter I, Corollary~5.5]{Conway:Fun_Analysis:2ed:1990}. As such, in what follows, it suffices to consider $X \defeq \ell^2$. Furthermore, if we let $\ell^2_0$ denote the countable dense subset of finitely-supported rational sequences of $\ell^2$, then it is straightforward to verify that $(\ell^2, d, \ell^2_0)$ is a computable metric space.

\begin{lemma}
\label{lemma:hilbert-decidable}
Assume that $X \defeq \ell^2$, with the countable dense subset $X_0 \defeq \ell^2_0$ of finitely-supported rational sequences, and let $B_0 \defeq ( X_0 \times \Q_{> 0}) \cup \{ \bot \}$. Then the consistency predicate on $P_f (B_0)$, which satisfies 
\begin{equation*}
\forall F \subseteq_f B_0: \ 
  \cons_{B(X)}(F) \iff
  \bigcap_{\beta \in F} \hat{\beta} \neq \emptyset,    
\end{equation*}
is decidable.      
\end{lemma}

\begin{proof}
The case of $F = \emptyset$ is trivial. Furthermore, we have $\hat{\bot} = X$, which is the unit element of intersection and can be safely removed. So, we assume that $F \neq \emptyset$ and $\bot \notin F$.

The key idea is to reduce the problem to a finite-dimensional one. Let
\begin{equation*}
F \defeq \{ (x_1,r_1),\ldots,(x_n,r_n) \},
\end{equation*}
with
$x_i \in \ell^2_0$ and $r_i \in \Q_{> 0}$. Since $x_1, \ldots, x_n \in \ell^2_0$, we have
\begin{equation*}
\exists k \in \N:  \quad 
  \mathrm{span}\{x_1,\ldots,x_n\} \subseteq V \defeq \R^k \times \{ 0 \}^\omega \cong \R^k.
\end{equation*}
By Proposition~\ref{prop:hilbert_projection}, it suffices to check non-emptiness of the intersection inside $V$. As such, $\cons_{B(X)}(F)$ holds if and only if the
system
\begin{equation}
  \label{eq:ball-system}
  \|y - x_i\|^2 \;\leq\; r_i^2, \qquad (1 \leq i \leq n),
\end{equation}
has a solution $y \in V$.  To express~\eqref{eq:ball-system} as a polynomial
system with rational coefficients, consider the standard basis $\{e_1,\ldots,e_k\} \subseteq V$ of $V$. Write $y = \sum_{j=1}^k t_j e_j$ with $t_j \in \mathbb{R}$.
Then
\begin{equation*}
      \|y - x_i\|^2 =
  \sum_{j=1}^k (t_j - a_{ij})^2,
\end{equation*}
where $a_{ij} \in \Q$ are the coordinates of $x_i$ in the basis $\{e_1,\ldots,e_k\}$. Hence,~\eqref{eq:ball-system} is a finite
system of polynomial inequalities in $t_1,\ldots,t_k$ with rational
coefficients, which can be expressed as a sentence in the first-order theory of real closed fields with rational parameters, {\ie}
\begin{equation*}
  \exists\, t_1,\ldots,t_k \in \mathbb{R}:\ 
  \bigwedge_{i=1}^{n} \Big(
  \sum_{j=1}^{k}(t_j - a_{ij})^2 \leq r_i^2 \Big).
\end{equation*}
By the decision method of Tarski~\parencite{Tarski:Decision_Method:1951}, the first-order theory of real closed fields is decidable.
\end{proof}

\begin{corollary}
\label{cor:hilbert-Cons-decidable}
    Under the same assumptions as Lemma~\ref{lemma:hilbert-decidable}, the consistency predicate on $P_f( \eta( F_C B_0))$, which satisfies:
    
    \begin{equation}
    \label{eq:cons_P_f_eta}
        \forall F_1, \ldots, F_n \in F_C B_0:  \quad \cons_{\D}\big( \{ \eta(F_i) \mid 1 \leq i \leq n\} \big) \iff \bigcap_{i=1}^n \bigcap_{\beta \in F_i} \hat{\beta} \neq \emptyset,
    \end{equation}
    is decidable, where $\D = \mathrm{RId}( F_CB_0, \ll_{H_C})$.
\end{corollary}

\begin{proof}
Let us first show that~\eqref{eq:cons_P_f_eta} holds:
\begin{itemize}
    \item ($\impliedby$) If $\bigcap_{i=1}^n \bigcap_{\beta \in F_i} \hat{\beta} \neq \emptyset$ then take any $x \in \bigcap_{i=1}^n \bigcap_{\beta \in F_i} \hat{\beta}$. We have:
    \begin{equation*}
        \forall 1 \leq i \leq n. \ \eta(F_i) \subseteq i_{HB}(x).
    \end{equation*}
    
    \item ($\implies$) Since $\cons_{\D}\big( \{ \eta(F_i) \mid 1 \leq i \leq n\} \big)$, for some maximal $I \in \mathrm{Max}( \mathrm{RId}( F_CB_0, \ll_{H_C}))$, we must have:
    \begin{equation*}
        \forall 1 \leq i \leq n. \ \eta( F_i) \subseteq I.
    \end{equation*}
    Since $\ell^2$ satisfies the FIP of closed balls, by Theorem~\ref{thm:FIP_iff_homeo}, for some $x \in \ell^2$, we must have $I = i_{HB}(x)$, hence,  $x \in \bigcap_{i=1}^n \bigcap_{\beta \in F_i} \hat{\beta}$.
\end{itemize}
Checking $\bigcap_{i=1}^n \bigcap_{\beta \in F_i} \hat{\beta} \neq \emptyset$ is of course decidable by Lemma~\ref{lemma:hilbert-decidable}. 
\end{proof}

\begin{lemma}
\label{lemma:effective_Hilbert_ell_2}
    Assume that $X \defeq \ell^2$, with the countable dense subset $X_0 \defeq \ell^2_0$ of finitely-supported rational sequences, and let
$B_0 \defeq (X_0 \times \Q_{> 0}) \cup \{ \bot \}$. Then, the domain $\mathrm{RId}( F_CB_0, \ll_{H_C})$ admits an effective structure. 
\end{lemma}

\begin{proof}
    We must verify the requirements of Item~(\ref{item:eff_given}) of Definition~\ref{def:eff_given}. We already know that the domain $\mathrm{RId}( F_CB_0, \ll_{H_C})$ is bounded-complete and by Lemma~\ref{lemma:hilbert-decidable}, the set $F_CB_0$ is recursively enumerable (in fact, recursive). Assume that $\{ F_i \}_{i \in \N}$ is an effective enumeration of the set $F_C B_0$. As such, $\eta(F_C B_0)$ can be enumerated as $\{ \eta(F_i)\}_{i \in \N}$. For the compatibility predicate, we just take:
    \begin{equation*}
    \Comp( S) \defeq \Weak( S) = \cons_{\D}( \{ \eta(F_i) \mid i \in S\}) ,
    \end{equation*}
    with $\D = \mathrm{RId}( F_CB_0, \ll_{H_C})$, which clearly satisfies~\eqref{eq:Str_Comp_Weak}. Furthermore, by Corollary~\ref{cor:hilbert-Cons-decidable}, $\Comp(S)$ is decidable.

    As for the relation $J(k,S)$ from~\eqref{eq:Join_Approx_J}, note that $\eta(F_C B_0)$ is closed under joins of bounded finite families. When $S = \emptyset$, we have $\join_{i \in \emptyset} \eta(F_i) = \bot_D = \eta(\{\bot\})$, and as a result, 
    \begin{equation*}
        J(k,\emptyset) \iff \eta(F_k)\ll\eta(\{\bot\})
    \end{equation*}
    is decidable. When $S \neq \emptyset$, for a bounded family $\{ \eta( F_i) \mid i \in S\}$, we have
    \begin{equation*}
        \join_{i \in S} \eta (F_i) = \eta \Big( \bigcup_{i \in S} F_i \Big) \in \eta (F_C B_0).
    \end{equation*}
    Hence, it suffices to show that the relation 
\begin{equation*}
    J_2(i, j) \defiff \eta( F_i)  \ll \eta( F_j) \iff F_i \ll_{H_C} F_j
\end{equation*}
    is recursively enumerable. In fact, we can show that this relation is decidable. 
    
Assume that $F_i = \{ (x^{(i)}_k, r^{(i)}_k) \mid 0 \leq k \leq k_i \}$ and $F_j = \{ (x^{(j)}_k, r^{(j)}_k) \mid 0 \leq k \leq k_j\}$. To decide whether $F_i \ll_{H_C} F_j$, for each $0 \leq k \leq k_i$, we must find a $0 \leq k' \leq k_j$ such that $( x^{(i)}_k, r^{(i)}_k) \ll ( x^{(j)}_{k'}, r^{(j)}_{k'})$, which, by equation~\eqref{eq:formal_ball_way_below}, is equivalent to $d( x^{(i)}_k, x^{(j)}_{k'}) < r^{(i)}_k - r^{(j)}_{k'}$, which is, in turn, equivalent to
\begin{equation*}
r^{(i)}_k - r^{(j)}_{k'} > 0 \text{ and } \Big( d( x^{(i)}_k, x^{(j)}_{k'})  \Big)^2  < \Big( r^{(i)}_k - r^{(j)}_{k'} \Big)^2.   
\end{equation*}
Since $x^{(i)}_k$ and $x^{(j)}_{k'}$ are elements of $\ell^2_0$, and $r^{(i)}_k$ and $r^{(j)}_{k'}$ are rational numbers, computing $\Big( d( x^{(i)}_k, x^{(j)}_{k'})  \Big)^2$ and $\Big( r^{(i)}_k - r^{(j)}_{k'} \Big)^2$ requires only rational arithmetic. Hence, $F_i \ll_{H_C} F_j$ is decidable.
\end{proof}

When $X$ is a finite-dimensional Hilbert space, a straightforward modification of the proofs of Lemmas~\ref{lemma:hilbert-decidable} and \ref{lemma:effective_Hilbert_ell_2} leads to the following result:
\begin{lemma}
\label{lemma:effective_Hilbert_fin_dim}
Assume that $X$ is a finite-dimensional Hilbert space, with a countable dense subset $X_0$ of rational tuples, and let
$B_0 \defeq (X_0 \times \Q_{> 0}) \cup \{ \bot \}$. Then, the domain $\mathrm{RId}( F_CB_0, \ll_{H_C})$ admits an effective structure. 
\end{lemma}

\begin{theorem}[Effective Structure]
\label{thm:effective_Hilbert}
    Every separable Hilbert space $X$ admits an effectively-given bc-domain representation.
\end{theorem}

\begin{proof}
When $X$ is infinite-dimensional, the proof follows from Lemma~\ref{lemma:effective_Hilbert_ell_2} and the fact that all separable infinite-dimensional Hilbert spaces are isometrically isomorphic to $\ell^2$~\parencite[Chapter I, Corollary~5.5]{Conway:Fun_Analysis:2ed:1990}. To be more precise, if $U: X \to \ell^2$ is an isometric isomorphism, then we can transport the effectively given bc-domain representation of $\ell^2$ along $U$.

The case of finite-dimensional Hilbert spaces can be proved similarly based on Lemma~\ref{lemma:effective_Hilbert_fin_dim}.
\end{proof}

\begin{remark}
    Assume that $X$ and $Y$ are two separable complete metric spaces satisfying the FIP of closed balls, and let $D_X$ and $D_Y$ be their corresponding bc-domain representations according to our construction. When $D_X$ and $D_Y$ are effectively given ({\eg}, when  $X$ and $Y$ are separable Hilbert spaces) it is possible to obtain an effective abstract $R$-structure presentation of the bc-domain $[D_X \to D_Y]$ of Scott continuous maps from $D_X$ to $D_Y$  via~\parencite[Section~4]{Smyth:Effectively:1977}. This suggests a notion of computability on the space $C(X;Y)$ of continuous functions from $X$ to $Y$.

To be precise, let $i_Y: Y \to D_Y$ be the embedding of $Y$ into $D_Y$. As discussed in Section~\ref{subsec:Densely_Injective_Property}, the envelope of $i_Y \circ f: X \to D_Y$ is an element of $[D_X \to D_Y]$. This suggests regarding a continuous function $f \in C(X;Y)$ as computable if it has a computable extension in the effectively given domain $[D_X \to D_Y]$.\footnote{Note that not every element of $[D_X \to D_Y]$ restricts to a total function in $C(X;Y)$.} We leave further development of this notion to future work.     
\end{remark}

\section{Concluding Remarks}
\label{sec:concluding_remarks}

We have introduced a canonical construction of bounded-complete domain (bc-domain) representations for complete metric spaces, obtained by applying the free bc-domain construction to the domain of formal balls. While the embedding of a complete metric space into the maximal elements of the resulting bc-domain is always dense, we have shown that it is surjective exactly for metric spaces satisfying the finite intersection property (FIP) of closed balls. This provides a geometric characterization of when the construction yields an exact domain representation, thereby linking domain-theoretic structures with classical properties of metric spaces.

A key feature of our approach is that it yields (weakly) effective structures. This is because, in contrast with earlier constructions of bc-domain representations, the use of formal balls avoids non-semi-decidable inclusion problems involving closed sets, allowing the approximation relation to be made recursively enumerable on a natural basis.

The effective structure established here opens the possibility of developing a computational theory of Banach spaces within bounded-complete domains. In particular, the lifting of maps via the densely injective property of bc-domains (Section~\ref{subsec:Densely_Injective_Property}) suggests a natural setting for studying computability of operators, fixed-point constructions, and higher-type functionals on spaces of analytic interest.

It is also interesting to investigate the properties of $\mathrm{Max}( RCL( B(X)))$ when the embedding $i_{RB}$ (or $i_{HB}$) is not surjective onto the maximal elements ({\eg}, with $X = c_0$ or $X = C([0,1])$. For instance, since $\mathrm{Max}( RCL( B(c_0)))$ is second-countable, it cannot be homeomorphic to $\ell^\infty$.

Furthermore, with $i_{RB}$, from $(X,d)$ we obtain $\mathrm{Max}( RCL( B(X)))$. Since $X$ is complete and $i_{RB}(X)$ is dense in $\mathrm{Max}( RCL( B(X)))$, any metric $\rho$ on $\mathrm{Max}( RCL( B(X)))$ that induces its relative Scott topology and restricts to the original metric on $X$ ({\ie}, $\forall x,y \in X: \rho( i_{RB}(x), i_{RB}(y)) = d( x, y)$) would force $i_{RB}$ to be surjective. In other words, when $i_{RB}$ is not surjective, the extra maximal points cannot arise merely as ordinary metric-completion points of $X$. They are different topological/domain-theoretic additions. It would be interesting to understand more precisely the structure and interpretation of these additional maximal elements.

\section*{Acknowledgement}
The authors sincerely thank Reinhold Heckmann for suggesting the use of free bc-domains.

\section*{Declaration on the Use of AI}

The fundamental ideas and mathematical framework of this article originated with the authors. During the preparation of the manuscript, AI agents (Claude Opus 5.5 (Anthropic) and ChatGPT GPT-6.2 and earlier versions (OpenAI)) were used as an auxiliary tool for critical assessment of mathematical arguments, identification of potential gaps in proofs, exploration of refinements to results and proofs, and improvement of the clarity and presentation of the manuscript. All AI-generated suggestions were critically examined by the authors, who take full responsibility for the mathematical results, proofs and final content of the article.



\printbibliography


\appendix

\section{Non-Semi-Decidability Results for Banach Spaces}
\label{sec:appendix:non-semi-dec-theorem}

In this appendix, we address some decision problems mentioned in Section~\ref{sec:Effectively-Given-Domains}, {\eg}, non-semi-decidability of determining $\bigcap_{1 \leq i \leq n} \cb( x_i, r_i)  \subseteq \cb( x_0, r_0)$ for a finite collection $\cb( x_0, r_0)$, $\cb( x_1, r_1)$, \ldots, $\cb( x_n, r_n)$ of closed balls. To that end, we recall some basic definitions.

By a $\Q$-vector space we mean a vector space over the field $\Q$ of rational numbers. A \emph{computable Banach space} is a separable Banach space $M$ together with a countable dense $\Q$-vector subspace $M_{\Q} \subseteq M$, called the \emph{rational basis}, such that:

\begin{enumerate}[(1)]
  \item $M_{\Q} \defeq \{ p_0, p_1, p_2, \ldots \}$ is recursively enumerable.

  \item Addition and scalar multiplication by rationals on $M_{\Q}$ are
        computable.
  \item The norm is computable on $M_{\Q}$, {\ie}, there is a Turing machine that on input $(m, n) \in \N \times \N$ outputs a rational $a$ satisfying $|\,\|p_m\| - a\,| \leq 2^{-n}$.
\end{enumerate}

\noindent
A name for a point $x \in M$ is a sequence $(v_n)_{n \in \N}$ of elements of $M_{\Q}$ with:
\begin{equation*}
    \forall n \in \N: \ \|x - v_n\| \leq 2^{-n}.
\end{equation*}
The point $x$ is said to be computable if it has a computable name.

The following are examples of computable  Banach spaces:
\begin{itemize}
    \item $\ell^1$: the completion of the set $\ell^1_0$ of finitely
supported rational sequences $f : \N \to \Q$ under the norm
$\|f\|_1 = \sum_n |f(n)|$. The rational basis is $\ell^1_0$.

\item $c_0$: the completion of $\ell^1_0$ under the norm $\|f\|_\infty = \sup_n |f(n)|$. The rational basis is again $\ell^1_0$, which
is dense in $c_0$ since every sequence converging to $0$ is uniformly approximated by its finite truncations.
\end{itemize}

Given a sequence of Banach spaces $(M_n, \| \cdot \|_n)_{n \in \N}$, their \emph{$\ell^1$-direct sum} $\bigoplus_{n \in \N} M_n$ is the Banach space consisting of all sequences $f = (f(n))_{n \in \N}$, with $f(n) \in M_n$ for each $n$, and $\sum_{n \in \N} \|f(n)\|_n < \infty$, equipped with the norm
\begin{equation*}
  \|f\| \defeq \sum_{n \in \N} \|f(n)\|_n.  
\end{equation*}
The rational basis of $\bigoplus_{n \in \N} M_n$ is the set of sequences $f$ with $f(n) \in (M_n)_{\Q}$ for each $n$ and $f(n) = 0$ for all but finitely many $n$. If each $M_n$ is a computable Banach space and the sequence
$(M_n)_{n \in \N}$ is computable, then $\bigoplus_{n \in \N} M_n$ is a computable Banach space. 

A bounded linear functional $F : \bigoplus_{n \in \N} M_n \to \R$ is constructed from a given sequence of functionals $F_n : M_n \to \R$ by $F(f) \defeq \sum_n F_n(f(n))$. If each $\|F_n\| \leq 1$, then $\|F\| \leq 1$, with equality if $\sup_n \|F_n\| = 1$. If the functionals $(F_n)_{n \in \N}$ are uniformly computable on the rational bases $(M_n)_{\Q}$, then $F$ is computable on the rational basis of $\bigoplus_{n \in \N} M_n$, since on finitely supported elements the sum is finite. The coordinate projection $\pi_i : \bigoplus_{n \in \N} M_n \to M_i$ defined by $\pi_i(f) \defeq f(i)$ is contractive: $\|\pi_i(f)\|_i \leq \|f\|$.

We consider the following predicate:
\begin{equation}
\label{eq:predicate_P:appendix}
  P(x_1, x_2, x_3, r, R) \defiff
  \cb(x_1, r) \cap \cb(x_2, r) \cap \cb(x_3, r)
  \;\subseteq\;
  \cb(0, R), 
\end{equation}
where $x_1$, $x_2$, and $x_3$ belong to the rational basis of the space and
$r, R \in \Q_{>0}$.

\begin{lemma}
\label{lemma:comp_Banach_norm_1}
Let $(M_n, F_n)_{n \in \N}$ be a computable sequence of computable Banach spaces each equipped with a computable norm-$1$ functional
$F_n : M_n \to \R$. Let $M \defeq \bigoplus_{n \in \N} M_n$ and
$F(f) \defeq \sum_{n \in \N} F_n(f(n))$. Then $F$ is a computable norm-$1$ functional
on $M$ and
\begin{equation*}
      F \text{ attains its norm} \iff \exists n \in \N: F_n \text{ attains its norm}.
\end{equation*}
\end{lemma}

\begin{proof}
Since each $\|F_n\| = 1$, we have $|F(f)| \leq \|f\|$, so $\|F\| \leq 1$. Also, from $\|F_n\| = 1$, we deduce
\begin{equation*}
\forall \epsilon > 0, \exists z \in M_n: \quad (\|z\| = 1) \wedge (| F_n(z)|> 1 - \epsilon).
\end{equation*}
For every $\epsilon > 0$, by embedding such a $z$ in the $n$-th summand, we obtain $\|F\| \geq 1- \epsilon$. Therefore, $\|F\| = 1$.

Computability of $F$ on the rational basis follows since the sum is finite
on finitely supported elements. If $F_n$ attains its norm at $z$ with
$\|z\|_n = F_n(z) = 1$ (replacing $z$ by $-z$ if necessary), define $f$ by $f(n) = z$ and $f(m) = 0$ for $m \neq n$. Then, $\|f\| = 1$ and $F(f) = 1$, so $F$ attains its norm.
Conversely, if $F(f) = \|f\| = 1$ (replacing $f$ with $-f$ if necessary) then $\sum_n F_n(f(n)) = \sum_n \|f(n)\|_n$, forcing $F_n(f(n)) = \|f(n)\|_n$ for all $n$. Since $f \neq 0$, for some $n_0 \in \N$, we have $f(n_0) \neq 0$, hence $F_{n_0}( f(n_0)/\|f(n_0)\|_{n_0}) = 1$.
\end{proof}

The following lemma is based on~\parencite[Lemma~2.1]{Normann2011}:

\begin{lemma}
\label{lemma:M_F_three_Balls}
Let $M$ be a computable Banach space with the rational basis $M_{\Q} \subseteq M$, and let $F : M \to \R$ be a computable bounded linear functional with $\|F\| = 1$. Define $M_F \defeq \R^2 \times M$ with rational basis $\Q^2 \times M_{\Q}$ and norm
\begin{equation*}
   \|(x, y, z)\|_F \defeq \max\bigl\{|x|,\;|y|,\;\|z\|_M,\;|x + y + F(z)|\bigr\}.   
\end{equation*}
Let $B_1$, $B_2$, and $B_3$ be the closed unit balls in $M_F$ centred at the
rational points $(2,0,0_M)$, $(0,2,0_M)$, and $(2,2,0_M)$, respectively. Then, $M_F$ is
a computable Banach space,
\begin{equation*}
  B_1 \cap B_2 \cap B_3 \neq \emptyset \iff
  F \text{ attains its norm,}   
\end{equation*}
and any witness point in $B_1 \cap B_2 \cap B_3$ has the form $(1,1,z)$
with $\|z\|_M = 1$, hence has $M_F$-norm at least $1$.
\end{lemma}

\begin{proof}
The norm $\|\cdot\|_F$ is computable on $\Q^2 \times M_{\Q}$, since $F$ is computable on $M_{\Q}$. For every point $(x,y,z)$, we have:

\begin{itemize}
    \item $(x,y,z)\in B_1 \iff \max\{|x-2|,|y|,\|z\|_M,|x+y-2+F(z)|\} \leq 1$,
    \item $(x,y,z)\in B_2 \iff \max\{|x|,|y-2|,\|z\|_M,|x+y-2+F(z)|\} \leq 1$,
    \item $(x,y,z)\in B_3 \iff \max\{|x-2|,|y-2|,\|z\|_M,|x+y-4+F(z)|\} \leq 1$. 
\end{itemize}

Membership in $B_1$ implies $x \geq 1$ and membership in $B_2$ gives $x \leq 1$, so $x = 1$. By symmetry $y = 1$. Membership in $B_1$ implies $\|z\|_M \leq 1$, and membership
in $B_3$ with $x = y = 1$ gives $|F(z)-2| \leq 1$, so $F(z) \geq 1$. Since $\|F\| = 1$ and $\|z\|_M \leq 1$ we have $F(z) \leq 1$, hence $F(z) = 1$ and $\|z\|_M = 1$, witnessing that $F$ attains its norm. The $M_F$-norm of
$(1,1,z)$ satisfies $\|(1,1,z)\|_F \geq |1| = 1$. 

The converse is immediate, because if $F(z) = \|z\|_M = 1$, then $(1,1,z)$ lies in all three balls.
\end{proof}

For the main construction of Theorem~\ref{thm:non-semi-decidable}, we need the following pairs of computable Banach spaces equipped with computable norm-$1$ functionals:

\begin{itemize}
    \item $(M_\top, F_\top)$, where $M_\top = \ell^1$ with rational basis $\ell^1_0$, norm $\|f\|_1 = \sum_n |f(n)|$, and functional $F_\top(f) = \sum_n f(n)$. Then $F_\top$ is computable on $\ell^1_0$, $\|F_\top\| = 1$, and $F_\top$ attains its norm at $e_0$.

\item $(M_\bot, F_\bot)$, where $M_\bot = c_0$ with rational basis $\ell^1_0$, norm $\|f\|_\infty = \sup_n |f(n)|$, and functional $F_\bot(f) = \sum_n 2^{-(n+1)} f(n)$. Then $F_\bot$ is computable on $\ell^1_0$ and $\|F_\bot\| = 1$. For any $f \in c_0$ with $\|f\|_\infty = 1$, we have $f(n) \to 0$, so $|F_\bot(f)| \leq \sum_n 2^{-(n+1)}|f(n)| < \sup_n |f(n)| = 1$, thus $F_\bot$ does not attain its norm.
\end{itemize}

\begin{theorem}
\label{thm:non-semi-decidable}
There exists a computable Banach space in which the predicate $P$ (from~\eqref{eq:predicate_P:appendix}) is not semi-decidable.
\end{theorem}

\begin{proof}
Let $(T_i)_{i \in \N}$ be an effective enumeration of all Turing
machines. For each $i, n \in \N$, define
\begin{equation*}
      (M_n^{(i)}, F_n^{(i)}) \defeq
  \begin{cases}
    (M_\top, F_\top), & \text{if } T_i \text{ halts within } n \text{ steps,}
    \\[4pt]
    (M_\bot, F_\bot), & \text{otherwise,}
  \end{cases}
\end{equation*}
which is computable in both $i$ and $n$ by simulating $T_i$ for $n$ steps.
For each $i$, let $M^{(i)} \defeq \bigoplus_{n \in \N} M_n^{(i)}$ with functional
$F^{(i)}(f) \defeq \sum_{n \in \N} F_n^{(i)}(f(n))$. By Lemma~\ref{lemma:comp_Banach_norm_1}, $F^{(i)}$ is a
computable norm-$1$ functional on $M^{(i)}$ and:

\begin{equation*}
    T_i \text{ halts} \iff  F^{(i)} \text{ attains its norm}.
\end{equation*}

We apply Lemma~\ref{lemma:M_F_three_Balls} to each $(M^{(i)}, F^{(i)})$ to obtain computable 
Banach spaces $X^{(i)} \defeq \R^2 \times M^{(i)}$ with three rational-centered unit balls $B_1^{(i)}$, $B_2^{(i)}$, and $B_3^{(i)}$ centered at $(2,0,0)$, $(0,2,0)$, $(2,2,0)$ in $X^{(i)}$, respectively, satisfying
\begin{equation*}
      B_1^{(i)} \cap B_2^{(i)} \cap B_3^{(i)} \neq \emptyset
  \text{ in } X^{(i)}
  \;\iff\; T_i \text{ halts,}
\end{equation*}
with any witness having $X^{(i)}$-norm at least $1$. Next, we define the computable Banach space
\begin{equation*}
    X \defeq \bigoplus_{i \in \N} X^{(i)}.
\end{equation*}
For each $i$, embed $X^{(i)}$ into $X$ as the $i$-th summand. The centers
of $B_k^{(i)}$, embedded in $X$, are rational points of $X$ supported only
in the $i$-th coordinate. We claim
\begin{equation*}
  B_1^{(i)} \cap B_2^{(i)} \cap B_3^{(i)} \neq \emptyset \text{ in } X
  \;\iff\;
  B_1^{(i)} \cap B_2^{(i)} \cap B_3^{(i)} \neq \emptyset \text{ in }
  X^{(i)}.    
\end{equation*}

The $(\Leftarrow)$ direction is immediate because a witness $h \in X^{(i)}$ embeds into $X$ with $X$-norm equal to its $X^{(i)}$-norm, and as such, it lies in all three balls in $X$. 

For the $(\Rightarrow)$ direction, let $\pi_i : X \to X^{(i)}$ be the contractive coordinate projection $\pi_i(h) = h(i)$. If $h \in B_k^{(i)}$ in $X$, then since the center $c_k^{(i)}$ is supported only in the $i$-th
coordinate,
\begin{equation*}
      \|\pi_i(h) - c_k^{(i)}\|_{X^{(i)}}
  = \|\pi_i(h - c_k^{(i)})\|_{X^{(i)}}
  \leq \|h - c_k^{(i)}\|_X \leq 1,
\end{equation*}
so $\pi_i(h) \in B_k^{(i)}$ in $X^{(i)}$. Hence any $h$ lying in all three
balls in $X$ projects to a witness in $X^{(i)}$. Therefore:
\begin{equation*}
      B_1^{(i)} \cap B_2^{(i)} \cap B_3^{(i)} \neq \emptyset \text{ in } X
  \iff T_i \text{ halts.}
\end{equation*}
Any witness $h \in B_1^{(i)} \cap B_2^{(i)} \cap B_3^{(i)}$ in $X$
satisfies
\[
  \|h\|_X \;\geq\; \|\pi_i(h)\|_{X^{(i)}} \;\geq\; 1 \;>\; \tfrac{1}{2},
\]
so $h \notin \cb(0, \tfrac{1}{2})$ in $X$. Writing $c_k^{(i)}$ for
the centers embedded in $X$:
\[
  P\!\left(c_1^{(i)},\, c_2^{(i)},\, c_3^{(i)},\, 1,\, \tfrac{1}{2}\right)
  \;\iff\;
  B_1^{(i)} \cap B_2^{(i)} \cap B_3^{(i)} = \emptyset \text{ in } X
  \;\iff\;
  T_i \text{ does not halt.}
\]
If $P$ were semi-decidable in $X$, then given any $i$ we could compute the
rational centers $c_1^{(i)}, c_2^{(i)}, c_3^{(i)}$ and run the
semi-decision procedure to semi-decide whether $T_i$ does not halt,
semi-deciding $\neg\mathrm{HALT}$. Since $\neg\mathrm{HALT}$ is not
semi-decidable, no such procedure exists.
\end{proof}

\begin{remark}
\label{remark:appendix_scope}
In the proof of Theorem~\ref{thm:non-semi-decidable}, the predicate $P\big(c_1^{(i)}, c_2^{(i)}, c_3^{(i)}, 1, \tfrac{1}{2}\big)$ holds exactly when the three balls have an empty intersection. Hence, in the space $X$ constructed there, it is not semi-decidable whether three closed balls with rational centres and radii have an empty intersection. By Proposition~\ref{prop:formal_balls_cons_closed_intersection}, this means that consistency of finite sets of basic formal balls is not decidable in general. This is the reason why, in Theorem~\ref{thm:weakly_effective}, we enumerate the strongly consistent sets instead.

The space $X$ does not satisfy the FIP of closed balls. Indeed, if $T_i$ does not halt, then $B_1^{(i)} \cap B_2^{(i)} \cap B_3^{(i)} = \emptyset$, whereas, for every $\epsilon > 0$, the three closed balls with the same centres and radius $1 + \epsilon$ have a common point, namely, the point $(1,1,z)$ of the $i$-th summand, for any $z \in M^{(i)}$ with $\| z \| \leq 1$ and $F^{(i)}(z) \geq 1 - \epsilon$. In a space with the FIP of closed balls, a finite family of closed balls has an empty intersection if and only if it still has an empty intersection after some enlargement of the radii. Nevertheless, Theorem~\ref{thm:hilbert_non_semi_decidable} below shows that the predicate $P$ need not be semi-decidable even in a computable Hilbert space.
\end{remark}

\begin{theorem}
\label{thm:hilbert_non_semi_decidable}
There exists a computable Hilbert space (which, by Lemma~\ref{lemma:dual_implies_FIP}, must satisfy the FIP of closed
balls) in which the predicate $P$ from~\eqref{eq:predicate_P:appendix}
is not semi-decidable.
\end{theorem}

\begin{proof}
Let $(T_i)_{i \in \N}$ be an effective enumeration of all Turing
machines. For each $i \in \N$, define
\begin{equation*}
  w_i \defeq
  \begin{cases}
    1+2^{-(t+1)}, & \text{if } T_i \text{ first halts at step } t,\\[4pt]
    1, & \text{if } T_i \text{ does not halt.}
  \end{cases}
\end{equation*}
Then $1 \leq w_i \leq \tfrac{3}{2}$, and the sequence $(w_i)_{i \in \N}$
is uniformly computable as a sequence of real numbers. Indeed, to
approximate $w_i$ within $2^{-k}$ accuracy, it suffices to simulate $T_i$ for $k+1$ steps. If it halts, we return the corresponding value of $w_i$, otherwise we return $1$ because any later halting time changes this approximation by less than $2^{-k}$.

Let $H_0 \defeq \ell^2_0$ be the $\Q$-vector space of finitely supported
rational sequences, and let $H_w$ be its completion under the norm
\begin{equation*}
  \|x\|_w \defeq
  \left(\sum_{i \in \N} w_i^2 x_i^2\right)^{1/2}.
\end{equation*}
This norm is induced by the inner product
$\langle x,y\rangle_w \defeq \sum_{i \in \N} w_i^2 x_i y_i$, and
\begin{equation*}
  \forall x \in H_0:\quad
  \|x\|_2 \leq \|x\|_w \leq \tfrac{3}{2}\|x\|_2.
\end{equation*}
Thus, $H_w$ is a separable Hilbert space. The rational vector operations
on $H_0$ are computable, and the norm is uniformly computable on $H_0$,
since each input has finite support and the weights are uniformly
computable. Hence $H_w$, with rational basis $H_0$, is a computable
Banach space. As a Hilbert space, it is a dual Banach space, so it
satisfies the FIP of closed balls by
Lemma~\ref{lemma:dual_implies_FIP}.

Let $\cb_w(x,r)$ denote the closed ball in $H_w$ with centre $x$ and radius $r$, and let $e_i \in H_0$ be the $i$-th coordinate vector, so that $\|e_i\|_w=w_i$. For each $i \in \N$, define
\begin{equation*}
  K_i \defeq
  \cb_w\!\left(\tfrac{1}{2}e_i,1\right)
  \cap \cb_w(e_i,1)
  \cap \cb_w\!\left(\tfrac{3}{2}e_i,1\right).
\end{equation*}
The three centres are pairwise distinct elements of $H_0$ and we have:
\begin{equation*}
 \forall x \in K_i: \quad
  \|x\|_w
  \leq \left\|x-\tfrac{1}{2}e_i\right\|_w
       +\left\|\tfrac{1}{2}e_i\right\|_w
  \leq 1+\tfrac{w_i}{2},
\end{equation*}
with the upper bound attained at $y_i \defeq \left(\tfrac{1}{2}+\tfrac{1}{w_i}\right)e_i$. 

By using $\|a e_i\|_w=|a|w_i$, we obtain $\|y_i-\tfrac{1}{2}e_i \|_w = 1$, $\|y_i-e_i\|_w = |1-\tfrac{w_i}{2} |$, and $\|y_i-\tfrac{3}{2}e_i \|_w = |1-w_i|$. Since $1 \leq w_i \leq \tfrac{3}{2}$, all three distances
are at most $1$, so $y_i \in K_i$, and
\begin{equation*}
  \sup_{x \in K_i}\|x\|_w = \|y_i\|_w = 1+\tfrac{w_i}{2}.
\end{equation*}
In particular, $K_i$ is non-empty for every $i$. We now obtain
\begin{align*}
  P\!\left(\tfrac{1}{2}e_i,e_i,\tfrac{3}{2}e_i,1,\tfrac{3}{2}\right)
  &\iff K_i \subseteq \cb_w\!\left(0,\tfrac{3}{2}\right)\\
  &\iff 1+\tfrac{w_i}{2} \leq \tfrac{3}{2}\\
  &\iff w_i=1\\
  &\iff T_i \text{ does not halt.}
\end{align*}
Consequently, a semi-decision procedure for $P$ would semi-decide $\neg\mathrm{HALT}$. Since $\neg\mathrm{HALT}$ is not semi-decidable, no such procedure
exists.
\end{proof}

\begin{remark}
\label{remark:hilbert_non_semi_decidable}
Theorem~\ref{thm:hilbert_non_semi_decidable} may appear to contradict Theorem~\ref{thm:effective_Hilbert} (which asserts the existence of an effectively given bc-domain representation) but this is not the case.. The decision procedure in Lemma~\ref{lemma:hilbert-decidable} uses exact rational coordinates in an orthonormal basis. Although each $w_i$ above is rational and the sequence is uniformly computable as a sequence of
\emph{real} numbers, the exact \emph{rational} values cannot be computed uniformly in $i$. This is because such an algorithm would decide whether $w_i=1$, and hence whether $T_i$ halts. Thus, the exact rational-coordinate procedures cannot be transferred uniformly to the given rational centres.
\end{remark}

\end{document}